\documentclass[floats,floatfix,amssymb,prd,twocolumn,superscriptaddress,nofootinbib]{revtex4-2}

\usepackage{graphicx}
\usepackage{bm}
\usepackage{amsmath}
\usepackage[colorlinks=true,linkcolor=blue,citecolor=blue,urlcolor=blue]{hyperref}
\usepackage{chngcntr}
\usepackage{dsfont}
\usepackage{xcolor}
\usepackage{ulem}
\usepackage{cleveref}
\usepackage{siunitx}
\usepackage{physics}
\usepackage{multirow}
\usepackage{centernot}
\Crefname{figure}{Fig.}{Figs.}\crefname{figure}{Fig.}{Figs.}\crefname{table}{Table}{Tables}\Crefname{table}{Table}{Tables}
\crefname{appendix}{App.}{Apps.}
\Crefname{appendix}{App.}{Apps.}
\crefname{equation}{Eq.}{Eqs.}
\Crefname{equation}{Eq.}{Eqs.}
\DeclareSIUnit\Msun{M_\odot}
\DeclareSIUnit\pc{pc}
\DeclareSIUnit\yr{yr}
\DeclareSIUnit\kpc{\kilo\pc}
\DeclareSIUnit\sigmaunit{\centi\meter\squared\per\gram}

\newcommand{\SIDM}{\ensuremath{\mathrm{SIDM}}}
\newcommand{\CDM}{\ensuremath{\mathrm{CDM}}}
\newcommand{\sSIDM}{\ensuremath{{s,\mathrm{SIDM}}}}
\newcommand{\collapse}{\ensuremath{\mathrm{collapse}}}
\newcommand{\cmaxcore}{\ensuremath{{c,\text{max core},\mathrm{SIDM}}}}
\newcommand{\cSIDM}{\ensuremath{{c,\mathrm{SIDM}}}}

\begin{document}

\title{Evolution of galactic halos with collisionless and self-interacting dark matter}

\author{Rotem Barnea}
\email{rotembarnea@mail.tau.ac.il}
\affiliation{Raymond and Beverly Sackler School of Physics and Astronomy, Tel Aviv University, Tel-Aviv 69978, Israel}

\author{Oren Slone}
\email{orenslone@tauex.tau.ac.il}
\affiliation{Raymond and Beverly Sackler School of Physics and Astronomy, Tel Aviv University, Tel-Aviv 69978, Israel}

\author{Kris Sigurdson}
\email{krs@phas.ubc.ca}
\affiliation{Department of Physics and Astronomy, University of British Columbia, Vancouver, BC V6T 1Z1, Canada}

\author{Marc Kamionkowski}
\email{kamion@jhu.edu}
\affiliation{William H.\ Miller III Department of Physics \& Astronomy, Johns Hopkins University, 3400 N.\ Charles St., Baltimore, MD 21218, USA}

\author{Robert R.\ Caldwell}
\email{robert.r.caldwell@dartmouth.edu}
\affiliation{Department of Physics and Astronomy, Dartmouth College, Hanover, NH 03755, USA}

\setcounter{footnote}{0}
\def\thefootnote{\arabic{footnote}}

\begin{abstract}
Dark matter self-interactions can produce both the shallow cores and the steep cusps inferred in galactic halos, but how much of the dark matter must participate? Gravothermal collapse of a subdominant component has been proposed both to explain the high central densities inferred from gravitational lensing by cluster galaxies and to seed supermassive black holes in the early Universe. We use spherical $N$-body simulations to follow the coupled evolution of self-interacting dark matter (SIDM) and collisionless cold dark matter (CDM) in isolated halos. We find that even when SIDM accounts for only 10\% of the halo mass, it can dominate the central density and draw in CDM, producing a steep cusp in the total density profile. The SIDM mass fraction $f$ has a much stronger effect on when the cusp forms than on its shape. At fixed scattering cross section, the gravothermal collapse time scales approximately as $f^{-2}$ for $f\gtrsim0.3$. At $f=0.1$, the SIDM core cools in the CDM-dominated potential, a signature of positive effective heat capacity. This prolonged cooling phase ends when the core's SIDM component becomes self-gravitating and begins to heat up, triggering runaway collapse. Reaching the same SIDM core density contrast takes about 250 times as long as in a pure SIDM halo at the same cross section. Mixed halos can thus develop steep central cusps while retaining CDM-dominated outskirts, although the long collapse times at small $f$ may limit their ability to explain the high central densities inferred from gravitational lensing.
\end{abstract}

\maketitle

\section{Introduction}
Theoretical, as well as some observational considerations such as the diversity of dynamical mass measurements observed in galaxies and dwarfs \cite{Kaplinghat:2015aga,Kamada:2016euw,Zentner:2022xux,Correa:2020qam,Zeng:2021ldo,Correa:2022dey,Nadler:2023nrd,Yang:2022mxl} motivate the study of self-interacting dark matter (SIDM) \cite{Spergel:1999mh,Tulin:2017ara,Buckley:2017ijx}. Explaining these observations seems to require dark matter (DM) halos that can accommodate both centrally cored and centrally cuspy density profiles. In SIDM, heat flow induced by self-interactions produces halo evolution with this behavior. If initial conditions resemble a Navarro–Frenk–White (NFW)~\cite{Navarro:1996gj} density profile, initial inward heat flow thermalizes the central region of the halo and cores the central density.\footnote{If baryons are present, the isothermal center can also be cuspy.} On longer timescales, outward heat flow to the cold external part of the halo induces gravothermal core-collapse leading to extremely cuspy central densities~\cite{Colin:2002nk,Kochanek:2000pi,Balberg:2002}.

Beyond this diversity problem, SIDM models can leave potentially observable imprints on other astrophysical phenomena. For example, observations of the effects of gravitational lensing by galaxy clusters can probe the DM distributions within individual galaxies. In particular, recent measurements~\cite{Natarajan:2026ztd} find dense galactic cores, as expected from gravothermal collapse of SIDM halos, with external regions similar to the distribution expected from CDM. The authors of Ref.~\cite{Natarajan:2026ztd} highlight that velocity-independent SIDM cross sections that are large enough to create the early core-collapsed halos required to explain the measurements could also induce optically thick ram pressure stripping of the outskirts of those halos, reducing the outer densities too much to be consistent with observations (see also Refs.~\cite{Adhikari_2025,Chiang_2026}). Although a velocity-dependent SIDM cross section could solve this issue, another potential solution proposed in Ref.~\cite{Natarajan:2026ztd} is a mixed SIDM-CDM model. 

Such a mixed model does not automatically produce the required phenomenology. One requirement would be that the mass on the outskirts is no longer prone to optically thick ram pressure. If the outskirts are highly CDM dominated then clearly ram pressure would not affect that region. However, any SIDM fraction in the outskirts could still be removed via ram pressure. Another requirement is that SIDM mass at the center not be removed by optically thin ram pressure. If that occurred, the motivation for invoking a mixed model would disappear. Finally, a mixed model that explains the lensing observations would still need to create a cuspy central region, even though that region might no longer be SIDM dominated. All of these considerations depend on the SIDM vs CDM fraction, their spatial distributions within the halo, and the interplay between the different effects.

In this paper, we study a mixed model focusing on the third consideration described above. Namely, we attempt to answer the question: \textit{given a mixed SIDM-CDM model with SIDM fraction ($f$), what is the spatial and temporal evolution of its central region?} Answering this question is also motivated by considerations beyond galaxy-scale lensing. For example, models of precisely this type have been invoked to accommodate ultra-strongly self-interacting DM (uSIDM) to assist in the creation of supermassive black hole seeds in the early Universe~\cite{Pollack:2015,Choquette_2019}. Similar models have also recently been studied in the context of dwarf galaxies~\cite{arani2026darkmatterpolytonalitysignatures}. Understanding the evolution of the system before black hole production could help identify observational signals. Finally, studying such models essentially involves evolving two types of particles (interacting and non-interacting) in their common gravitational potential. Beyond the narrow scope of mixed CDM-SIDM models, this setup is highly reminiscent of a stellar distribution evolving alongside an SIDM halo. Our study therefore lays some of the groundwork for studies of that type \cite{Vogelsberger_2014,Roberts_2025,Adhikari_2025}.

In this study, we use a fork\footnote{The simulation was rewritten in Python and adapted to natively support multiple DM species and provide a better tracking of the scattering dynamics.} of the recently developed \verb|NSphere| code for evolving self-gravitating halos \cite{Kamionkowski:2025uae} with SIDM \cite{Kamionkowski:2025fat} (see also Ref. \cite{Gurian:2025zpc}) to study the evolution of DM models where a fraction $f$ of the DM is self-interacting and the rest is collisionless. We perform a suite of simulations, varying over $f$ and velocity-independent SIDM cross sections, to determine the expected evolution of these systems.

We find that co-evolving SIDM-CDM halos exhibit many properties similar to those of fully SIDM halos. In particular, the SIDM component still undergoes core-collapse even for small SIDM fractions, although the rate of collapse slows down as CDM becomes more and more dominant. As the CDM fraction increases, the collapse changes in a fundamental way: when SIDM dominates, the core has negative heat capacity and therefore increases in temperature as heat flows out of the system; when CDM dominates the SIDM can be thought of as evolving in an external potential which makes the heat capacity positive, leading to a core that increases in density while \textit{decreasing} in temperature. Eventually, the SIDM core becomes dense enough such that it  dominates the local potential and its heat capacity becomes negative, allowing the core to increase in temperature and undergo runaway core-collapse, albeit after a significant time delay and with a colder core.

We find that even for small fractions of SIDM, the CDM component also evolves under the changing SIDM potential and the total density profile can become extremely cuspy at late times. This has important implications for observations. Additionally, we find that mixed models break some of the scaling properties observed in fully SIDM evolution. In this study, we quantify this statement and find relations between the scale densities, radii, velocity dispersions, and timescales, and the SIDM fraction $f$.

The paper is organized as follows. First, we present the simulation setup including details of the specific simulation suites performed for this study. We then present some intuitive arguments connecting the regular SIDM picture with the mixed model through simple scaling relations. This is followed by a presentation of our main results. The study ends with a summary of our findings and conclusions. The appendix presents additional results, derivations, and details required for reproducing our results.

\section{Simulation Setup}

All simulations in this study were initialized as NFW density profiles~\cite{Navarro:1996gj} with isotropic velocity distributions. The mixed SIDM-CDM model is implemented assuming that the initial density profiles for each component have the same scale radius and differ only in their normalizations, namely
\begin{eqnarray}
    \rho_\SIDM(r,t=0) & = & f \rho_\mathrm{NFW}(r), \nonumber\\
    \rho_\CDM(r,t=0) & = & (1-f) \rho_\mathrm{NFW}(r),
\end{eqnarray}
where $f$ is a constant. For the initial NFW profile (including both the SIDM and CDM components), we adopt a benchmark halo with $M_{200} = \SI{2e11}{\Msun}$ and concentration $c_{200}=12.9$.\footnote{Everywhere in this study, virial mass refers to $M_{200}$ and concentration refers to $c_{200} \equiv r_{200}/r_s$, with $M_{200}/(4\pi r_{200}^3/3) \equiv 200 \rho_\mathrm{crit}$ and $\rho_\mathrm{crit}$ was calculated using Planck 2018 cosmological parameters~\cite{Plank2018} at $z=0$.} The scale radius and density producing these parameters are $r_s\approx\SI{9.6}{\kpc}$ and $\rho_s\approx\SI{0.01}{\Msun\per\cubic\pc}$. The density profile was truncated by multiplying it by $\bqty{1+(r/r_{200})^4}^{-1}$, where $r_{200} = c_{200} r_s$.

The simulation samples particles from the initial NFW distribution function using an Eddington inversion, assuming spherical symmetry and isotropy (i.e. the distribution function is energy-dependent and angular momentum-independent). We have generated multiple simulation instances with different SIDM cross sections and SIDM fractions, each sampled with a different seed. To set the SIDM fraction, particles were randomly selected to be self-interacting, with those not selected set as collisionless.

When discussing cross sections, we employ the convention of using ``cross section per unit DM mass'' $\sigma_m = \sigma/m_\chi$ which is the particle model value that controls the scattering rate. Scattering is performed by assuming a velocity-independent cross section. Ref.~\cite{Outmezguine:2022bhq} showed that (for SIDM-only halos with $f=1$) a velocity-independent cross section can be thought of as an effective cross section of a velocity-dependent case. If the same holds true for a mixed model, one could recast our results for a velocity-dependent cross section.

The mathematical implementations in the simulation code used in this study are identical to those covered in \cite{Kamionkowski:2025fat,Kamionkowski:2025uae}. However, the code itself is a re-implementation of the \verb|NSphere| package \cite{Kamionkowski:2025fat} written in Python and vetted against the original \verb|NSphere| code to ensure it produces the same results.\footnote{We compared the results for various combinations of SIDM cross sections $\sigma_m = \numlist{30;40;50}$ $\unit{\sigmaunit}$, and SIDM fractions $f \in \qty{0.1,0.3,0.5,1}$, finding that the results from the two codes produce similar density profiles and differ in time to core-collapse by at most $\order{10-30\%}$.} The new code was further developed to support multiple particle types and enhanced tracking of particles and scattering events during the simulation run.

The computational run time increases significantly when $\sigma_m$ and / or $f$ are small, and therefore some of our simulation runs did not reach core-collapse in the time allocated to them. A single simulation run with $\sigma_m = 50$ cm$^2$/g and $f=0.1$ with $10^5$ particles was performed using a development version of \verb|NSphere|\footnote{\texttt{NSphere} continued development after writing the Python-based simulation used here; the main new features include support of anisotropic initial conditions \cite{kamionkowski2025gravothermalcollapseselfinteractingdarkmatter}, improvements in energy conservation, and the ability to simulate different types of DM particles (i.e. SIDM and CDM).} and was able to reach core-collapse. Since this \verb|NSphere| development code is slightly different from that used for all other results presented in this study, small numerical variations in the results could be present. We have verified that where the results from the two codes overlap, the differences are insignificant.

Our simulation suites cover a large range of SIDM velocity-independent cross sections, from $\sigma_m = \SI{1}{\sigmaunit}$ to $\SI{50}{\sigmaunit}$. This range has been chosen to cover cross sections of interest that have the capacity to produce gravothermal core-collapse in SIDM halos over cosmic timescales, while remaining in the long mean free path (LMFP) regime~\cite{Balberg:2002} throughout most of the evolution. As noted by Ref.~\cite{Pollack:2015}, adopting NFW profiles as initial conditions is reasonable provided that $\sigma_m f \rho_s r_s \leq 1$. For our choices of $\rho_s$ and $r_s$ this gives $\sigma_m f \le \SI{50}{\sigmaunit}$.

We conducted five simulation suites. For each suite, we fixed the cross section per unit mass $\sigma_m$ and varied the SIDM fraction $f$. As mentioned above, for smaller values of $\sigma_m$ and $f$, simulation run times become very long and therefore these runs were only used to probe the early stages of the dynamical evolution. The cross section choices $\sigma_m$, values of $f$, number of particles used for each suite, and whether they were run until reaching core-collapse, are summarized in \cref{table:parameters}.

\begin{table}[ht]
\setlength{\tabcolsep}{1.2pt}\begin{tabular}{ |c|c|c| }
\hline
 \rule[-2ex]{0pt}{5ex}$\sigma_m \pqty{\unit{\sigmaunit}}$ & $N_\mathrm{particles}$ & $f$ (in \textit{italic} = did not reach collapse) \\
\hline\hline
 1 & 100,000 & \numlist{0.8;0.9;1} \\
 \hline
 \multirow{2}{*}{5} & \multirow{2}{*}{500,000} & \textit{0.1}, \textit{0.2}, \textit{0.3}, \textit{0.4}, \textit{0.5}, \textit{0.6}, 0.7\\
   &  & \numlist{0.9;1} \\
 \hline
 10 & 500,000 & \numlist{0.5;0.6;0.7;0.8;0.9;1} \\
 \hline
 \multirow{2}{*}{30} & \multirow{2}{*}{500,000} & \textit{0.1}, \textit{0.2}, 0.3, 0.325, 0.35, 0.375, \\
   &  & \numlist{0.4;0.5;0.6;0.7;0.8;0.9;1} \\
 \hline
 \multirow{2}{*}{50} & \multirow{2}{*}{500,000} & \textit{0.1}, ${0.1}^\dagger$, \textit{0.2}, 0.3, 0.325, 0.35, 0.375, \\
  &  & \numlist{0.4;0.5;0.6;0.7;0.8;0.9;1} \\
\hline
\end{tabular}
\caption{Simulation parameters for the different simulation suites run in this study. Values in \textit{italic} represent runs that reached max-core but did not reach core-collapse. The $\sigma_m=50$ cm$^2$/g with $f=0.1$ simulation run was also implemented separately in a development version of \texttt{NSphere} and was able to reach the core-collapse stage of its evolution (marked $\dagger$; that simulation was run with $10^5$ particles). The results of that run are also presented in this study.}
\label{table:parameters}
\end{table}

\section{Self Similarity and Scales}

Many studies have shown that SIDM halos in isolation exhibit highly self-similar evolution \cite{Balberg:2002,Outmezguine:2022bhq, Slone:2021nqd, bosch2026fastrevisedcalibrationsidm}. Namely, variations between initial conditions or cross section parameter choices mainly affect the time-dependent scales of the evolution, while the scale-free solution is universal and time-independent.\footnote{This statement is conditioned on the scattering regime. Self-similarity exists only when $\sigma_m f \rho_s r_s$ is held constant, or when its value is either $\ll1$ (long mean free path (LMFP) regime) or $\gg1$ (short mean free path (SMFP) regime) \cite{bosch2026fastrevisedcalibrationsidm}.}

The mixed model considered in this study assumes initial conditions for the CDM component whose density differs from that of the SIDM component only by the constant factor $(1-f)/f$ for all $r$. That is, the CDM has the same initial scale radius as the SIDM. One might expect that the evolution of the CDM component could introduce new scales into the  evolution of the (no longer self-gravitating) SIDM component and break the self-similarity discussed above. However, we find that for our choice of initial conditions this does not occur and self-similarity is evident in the evolution, even for subdominant SIDM components.

In the SIDM-only case, the scales are time dependent, however in the mixed models considered here the scales become dependent also on $f$. If the SIDM component has a core density $\rho_\cSIDM$ and a core radius $r_\cSIDM$, the self-similar density evolution has the functional form,
\begin{equation}
    \rho(r,t) = \rho_\cSIDM(t,f) \bar{\rho}\pqty{\frac{r}{r_\cSIDM(t,f)}}
\end{equation}
where all the time and $f$ dependence enters within the scales $\rho_\cSIDM$ and $r_\cSIDM$, and the function $\bar{\rho}\pqty{\bar{r}}$ with $\bar{r} \equiv r/r_\cSIDM$ is time- and $f$-independent (one can define an analogous core velocity dispersion scale $\nu_\cSIDM(t,f)$). In the SIDM-only case, there is an additional simplification to the evolution -- the time dependence of the scale density and velocity dispersion depend on time only through the scale radius. As shown below, we find this to be true for the mixed case as well (for the $f$ values tested in this study); however, the dependency on $f$ is more complex. Namely, for the SIDM component, we find that $\rho_\cSIDM(t,f) \to \rho_\cSIDM(r_\cSIDM(t,f))$ and $\nu_\cSIDM(t,f) \to \nu_\cSIDM(r_\cSIDM(t,f),f)$. The core density scale depends solely on the core radius, while the core velocity dispersion has a non-trivial $f$ dependence beyond that of $r_\cSIDM(t,f)$.

\begin{figure}[t]
\includegraphics[width=1\columnwidth]{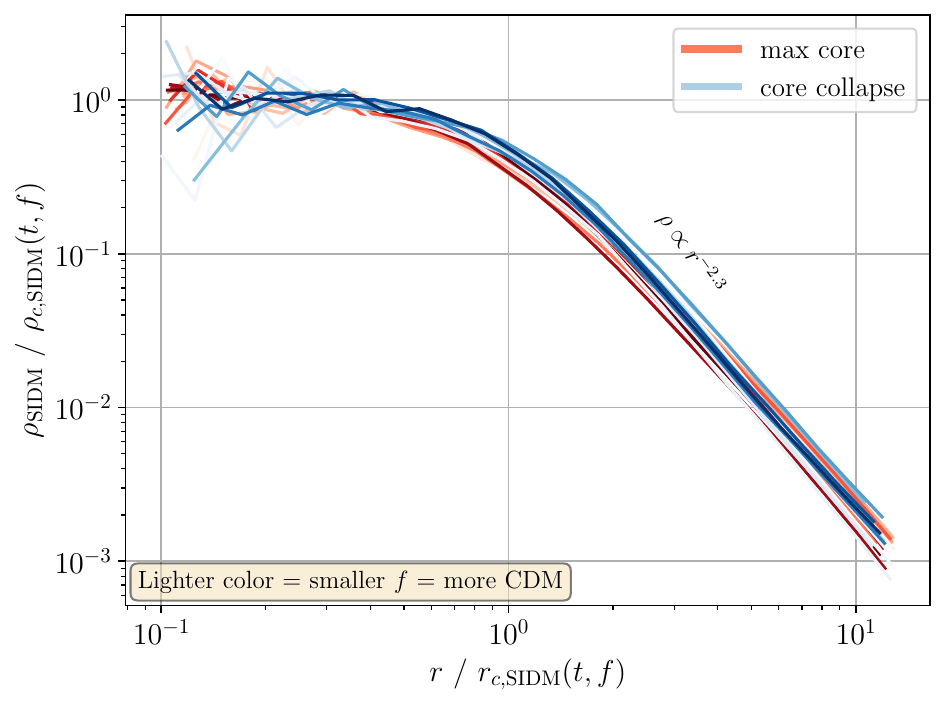}
     \caption{Density profiles of the SIDM simulations with $\sigma_m=\SI{50}{\sigmaunit}$, for different values of $f$. The density is scaled by the inner core density of the SIDM particles (at each time) and the radius is scaled by the inner core radius of the SIDM particles. Red curves correspond to simulation snapshots at the time of maximal core, and blue curves correspond to simulation snapshots at the time of core-collapse (as defined in the text). For each set of curves, the shading corresponds to the value of $f$ -- the lighter the shading, the lower the value of $f$ and smaller (larger) the SIDM (CDM) component. Simulation runs with $f < 0.3$ did not advance sufficiently in time, and were therefore not included in the core-collapse (blue) curves. For all values of $f$ plotted here, and at all times, the scaled density as a function of the radius maintains a self-similar form, with a slope of approximately $\rho_\SIDM \propto r^{-2.3}$.}
\label{fig:SIDM density}
\end{figure}

\begin{figure}[t]
\includegraphics[width=1\columnwidth]{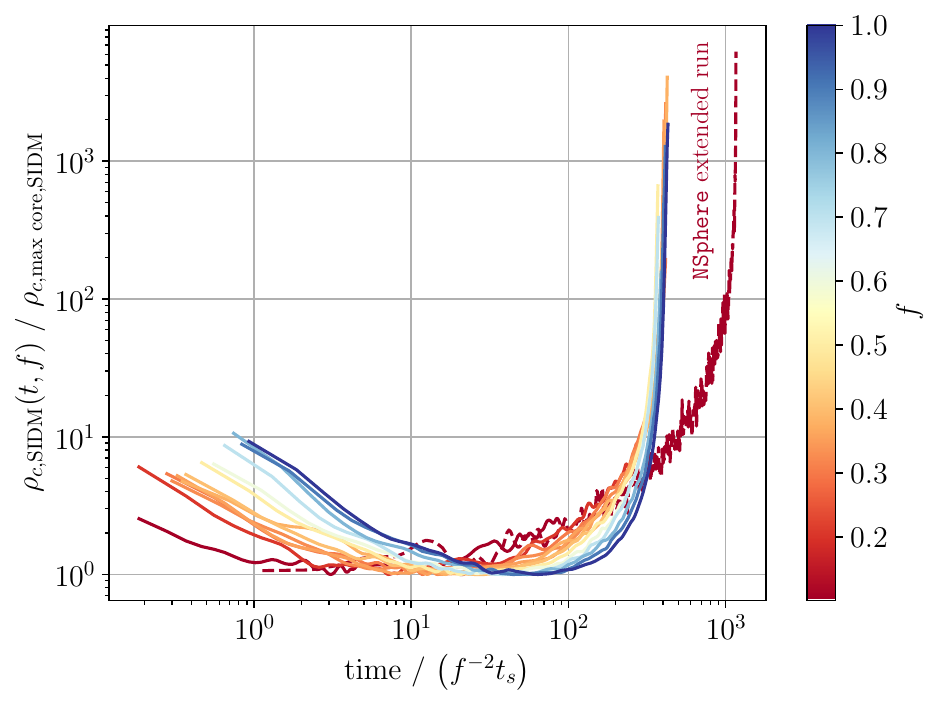}
     \caption{Core density of the SIDM particles as a function of time for different values of $f$, for the simulation suite with $\sigma_m=\SI{50}{\sigmaunit}$. The core density is scaled by the SIDM density of the inner core during the max-core phase (minimal core density) and time is scaled by $f^{-2}t_s$. The color of each curve corresponds to the SIDM fraction $f$. Simulations with values of $f\ge0.3$ underwent core-collapse evolution within our run times, with rapid increases in density at late times. The time to reach collapse turns out to slow down as $\sim f^{-2}$. Simulations with $f<0.3$ show different temporal evolution and did not reach our requirement for core-collapse within the runtime of the simulation (spanning up to $t \sim \SI{200}{\giga\yr}$). The $f = 0.1$ dashed curve shows the results of a simulation that was run for an extended time, reaching core-collapse at a later time (this simulation used a development version of \texttt{NSphere}, see main text for details).}
\label{fig:core density}
\end{figure}

In this study, we find these results empirically by analyzing the outcome of our simulation suites. In \cref{app:fluid}, we present a set of fluid equations that describe the evolution observed in the simulations, and explain some of the scaling relations found in this study. In upcoming work, we will fully solve these fluid equations for such a mixed SIDM-CDM system.

It is convenient to describe the scales discussed above in unitless form, with $\rho_\cSIDM$ in units $\rho_s$ of the initial NFW profile, $r_\cSIDM$ in units $r_s$ of that profile, and the units of $\nu_\cSIDM$ and $t$ given by combinations of $\rho_s$ and $r_s$. The velocity units are $\nu_s \equiv \sqrt{G M_s/r_s} = \sqrt{4\pi G \rho_s}r_s$, with $M_s \equiv 4 \pi r_s^3\rho_s$. With these definitions, the time units can be the scattering time scale $t_s \equiv \pqty{C a \rho_s \nu_s \sigma_{m,\mathrm{eff}}}^{-1}$ with $a \equiv \sqrt{16/\pi}$ and $C\approx0.8$.\footnote{The order unity parameter $C$ accounts for the only approximate agreement between fluid equation results and simulations in the LMFP regime~\cite{Balberg:2002}.} In our case with a velocity-independent cross section, $\sigma_{m,\mathrm{eff}} = \sigma_m$. In everything that follows, we will use the convention that $\rho_s$ and $r_s$ are those of the initial total density profile (SIDM + CDM).\footnote{The SIDM component has a scale density equal to $f \rho_s$ and a scale radius equal to $r_s$. The CDM has a scale density of $(1-f)\rho_s$.}

An important diagnostic for analyzing the results of simulations is the central core density $\rho_\cSIDM(t,f)$, and the core radius $r_\cSIDM(t,f)$ of the SIDM component (the specific way in which we numerically evaluate these scales from the simulation data is detailed in \cref{app:inner core definition}). Both scales vary with time, and two special times are of particular interest. First is the time at which the core radius is largest and the core density is smallest.\footnote{Strictly speaking, these times need not precisely coincide, but we approximate them as both equal to the time of maximal core.} We denote this time as the ``maximal core" time $t_\text{max core}$ and denote the central density at that time to be $\rho_\cmaxcore$. Second is the time at which the SIDM component is deep within the core-collapsed regime. We denote this time as the ``core-collapse" time $t_\collapse$, and define it as the time at which $\rho_\cSIDM = 100 f \rho_s$, namely the SIDM core density grows to 100 times larger than the initial SIDM-only scale density.\footnote{For the \texttt{NSphere} $f=0.1$ simulation, we choose $300 f \rho_s$ since when $\rho_{c,{\rm SIDM}}=100f\rho_s$ core collapse is not yet in its exponential phase.} Below we show that in the mixed model case, $t_\collapse \approx 300 f^{-2.1}t_s$. For $f=1$ this gives $t_\collapse \approx 300\,t_s$, consistent with earlier fluid and N-body results for isolated halos~\cite{Balberg:2002,Palubski:2024ibb,bosch2026fastrevisedcalibrationsidm}.

\section{Results}

\begin{figure}[!t]
    \includegraphics[width=0.48\textwidth]{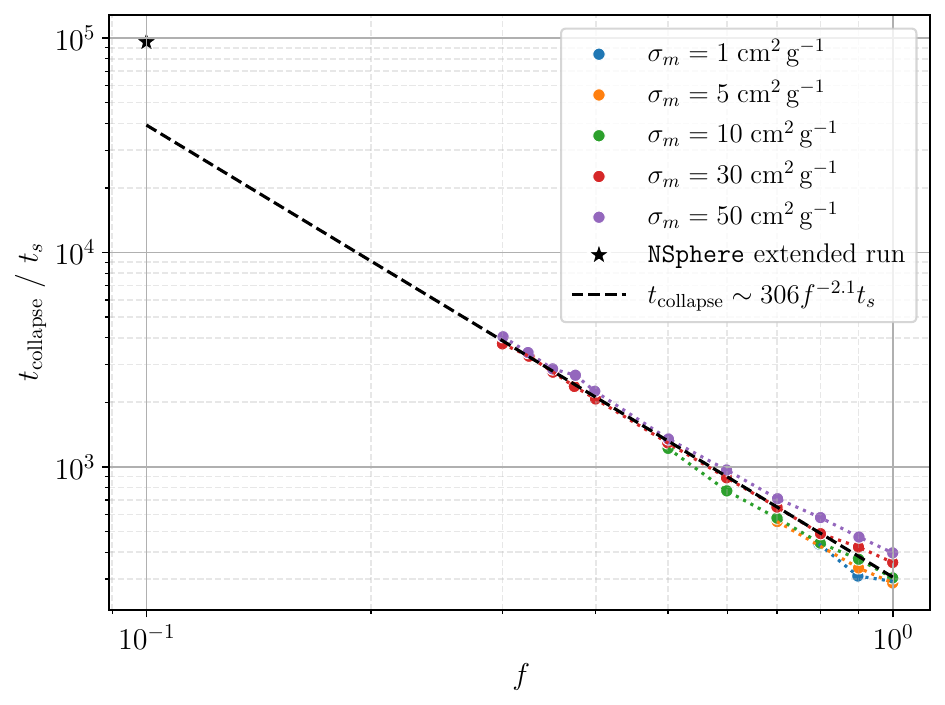}
     \caption{SIDM collapse time as a function of $f$, for different cross section values. The collapse time is scaled by $t_s \equiv \pqty{C a \rho_s \nu_s \sigma_m}^{-1}$ with $a=\sqrt{16/\pi}$ and $C=0.8$ an order unity parameter \cite{Balberg:2002}. For $f \ge 0.3$, we find an approximately cross section-independent function of the form $t_\collapse \approx 306 f^{-2.1} t_s$ (no dependence beyond that of $t_s$). The slight deviations at high $f$ could stem from violation of the LMFP regime approximation at higher cross sections. The star shows the collapse time for an $f=0.1$ run performed using \texttt{NSphere} (see main text for details), showing a change in the scaling behavior at low $f$.}
\label{fig:collapse time}
\end{figure}

\begin{figure}[!t]
    \includegraphics[width=0.48\textwidth]{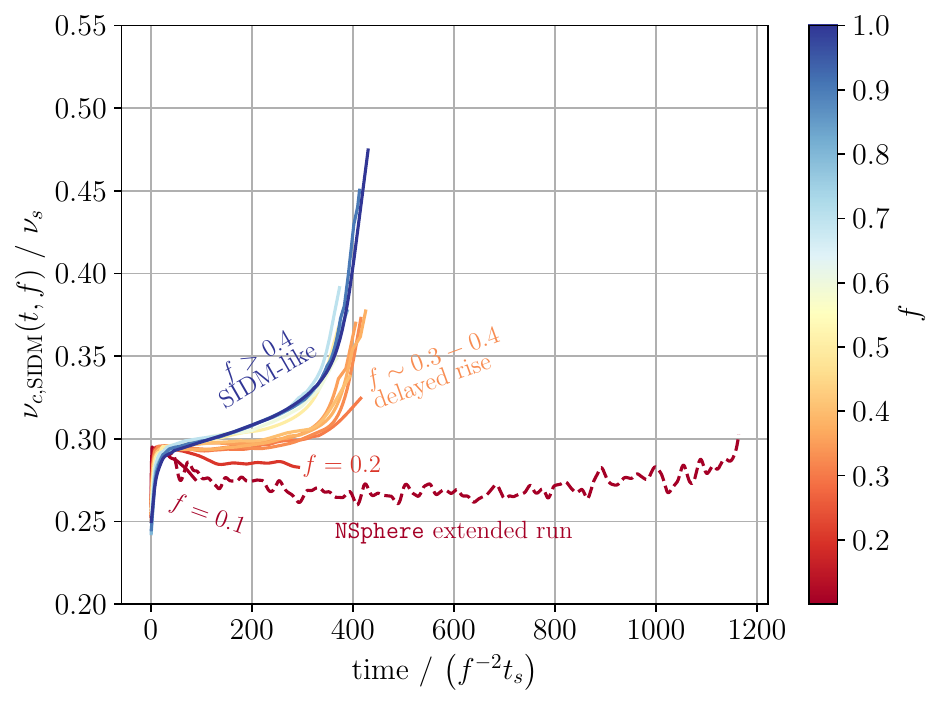}
     \caption{Core 1D velocity dispersion of the SIDM particles as a function of time for different values of $f$, for the simulation suite with $\sigma_m=\SI{50}{\sigmaunit}$. The core velocity is scaled by $\nu_s$, and time is scaled by $f^{-2}t_s$. The color of each curve corresponds to the SIDM fraction $f$, and the dashed curve is the \texttt{NSphere} run for $f=0.1$. Different behaviors are observed for different classes of $f$ values. For $f\ge0.3$ the initially rapid increase during the core formation stage is followed by a prolonged mild increase (for $f \sim \numrange{0.3}{0.4}$ this stage is almost constant in time) and an eventual rapid increase during the final stages of core-collapse. Time to reach this final stage increases significantly with decreasing $f$ (approximately as $f^{-2}$). For $f<0.3$ the trend reverses since heat capacity becomes positive, and the core's velocity dispersion decreases beyond the initial core forming stage. At very late times, the core's density can become large enough such that its heat capacity becomes negative, allowing for the onset of runaway gravothermal core-collapse.}
\label{fig:core velocity dispersion SIDM}
\end{figure}

This section presents the main results of our study. We show that the SIDM component in the mixed model undergoes similar evolution to that of a fully SIDM halo and retains a self-similar evolution, with all time dependence existing only in the (now $f$-dependent) scale density and radius. Much of what we find can be understood by considering that the SIDM is embedded within an evolving background CDM potential that affects the heat capacity of the SIDM and therefore the ultimate behavior of collapse. In addition, the CDM component itself evolves in the background SIDM potential, tracking the SIDM density as it shrinks and then grows, even when the SIDM component is subdominant. The result is that even for small fractions of SIDM, the total DM density profile can evolve substantially, with potential implications for observations. Below we present the details of our findings.

\begin{figure*}[!t]
    \centering
    \includegraphics[width=0.48\textwidth]{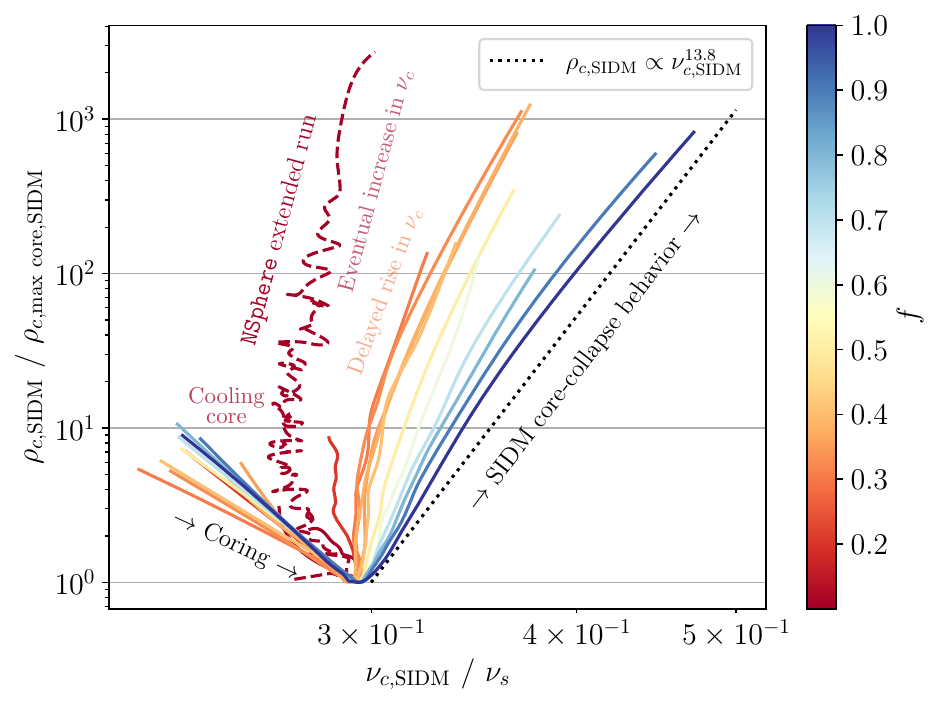}\hfill
    \includegraphics[width=0.48\textwidth]{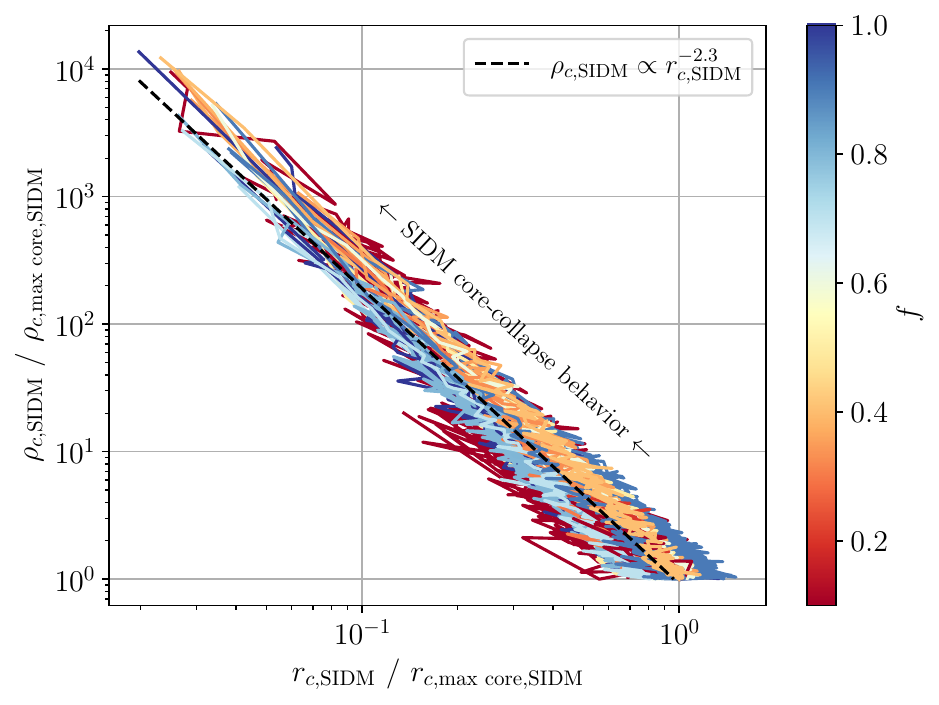}
      \caption{\textbf{Left:} Scaling relations between the core density and core velocity dispersion for the SIDM particles in the $\sigma_m=\SI{50}{\sigmaunit}$ suite. Core density is scaled by the density at max-core time and core velocity is scaled by $\nu_s$. The color of each curve corresponds to the SIDM fraction $f$ and the dashed curve corresponds to the $f=0.1$ \texttt{NSphere} run. The direction of time for the core forming and core collapsing phases is indicated on the figure. Core densities initially decrease during core formation and then increase during core-collapse. For $f\ge0.3$ the SIDM core has negative heat capacity and thus velocity dispersions increase during core-collapse. For $f < 0.3$ the SIDM core has positive heat capacity and thus velocity dispersions decrease during core-collapse. At late times, the heat capacity sign flips, allowing $\nu_c$ to increase. The dotted black line shows $\rho_c\propto\nu_c^{2\alpha/(\alpha-2)}$, the scaling implied by the Jeans equation with $\alpha\simeq2.34\approx2.3$, the slope of the $f=1$ run in the right panel. \textbf{Right:} Scaling relation between core density and core radius for the SIDM particles in all simulation suites (all values of $\sigma_m$ and $f$). Each simulation was sampled at multiple times (with different core sizes), and curves in the panel trace those points. Both core density and core radius are scaled by their max-core values. The color of each curve corresponds to the SIDM fraction $f$. There is a clear scaling relation of approximately $\rho_\cSIDM \propto \pqty{r_\cSIDM}^{-2.3}$ which is independent of time, $f$, or $\sigma_m$.}
\label{fig:core scaling}
\end{figure*}

\Cref{fig:SIDM density} shows the density profile of the SIDM component for the $\sigma_m=\SI{50}{\sigmaunit}$ simulation suite. The result is presented with radius $r$ scaled to the SIDM core radius $r_\cSIDM(t,f)$, and density $\rho_\SIDM$ scaled to the SIDM core density $\rho_\cSIDM(t,f)$. For each of the values of $f$ simulated in this suite, the rescaled density profile is plotted at two times -- maximal core (red shades) and core-collapse (blue shades). Dark colors correspond to large values of $f$ and light colors correspond to small values. This presentation highlights the self-similarity of the SIDM density profiles throughout the evolution -- all time-dependence and all $f$-dependence of the density profile enters only through the time and $f$-dependent scales $r_\cSIDM(t,f)$ and $\rho_\cSIDM(t,f)$. Importantly, the shape of the self-similar profile for all $f$ values is exactly that of SIDM only ($f=1$), and the shape of that profile can be easily found using the fluid approach of 
Ref.~\cite{Balberg:2002}, with e.g. a characteristic central cuspy slope of approximately $\rho_\SIDM \propto r^{-2.3}$.

\Cref{fig:core density} shows the evolution of the SIDM core density $\rho_\cSIDM(t,f)$ as a function of time $t$ and SIDM fraction $f$ for the $\sigma_m=50$ cm$^2$/g suite. Different colored curves correspond to different values of $f$ and the dashed curve is the \texttt{NSphere} run that was able to core-collapse with $f=0.1$. The core density is normalized to $\rho_\cmaxcore$ so that all curves reach a minimal value of unity. Note that $\rho_\cmaxcore(f)$ itself turns out to be a universal function of $f$, independent of cross section, as is shown in \cref{app:max core scaling}. The horizontal axis is time in units of $f^{-2} t_s$ which turns out to align all curves with $f\ge0.3$ to have the same core-collapse timescale.\footnote{When fitting the collapse time as a function of $f$ over all suites, the best-fit power-law is $t_\collapse \propto f^{-2.1}$. When fitting only the $\sigma_m=\SI{50}{\sigmaunit}$ suite the best-fit is $t_\collapse \propto f^{-1.95}$. The difference stems from the LMFP approximation starting to break at high $\sigma_m$, causing a small dependency of the scaling power on $\sigma_m$. In the figure, we use the approximate $f^{-2}$ scaling.} Namely, we find that for all those values of $f$, core-collapse occurs at around $\mathcal{O}(300) \times f^{-2} t_s$ (for a given set of $\rho_s$ and $r_s$, decreasing the fraction of SIDM by a factor $f$, increases the time for collapse by a factor $f^{-2}$). The $f=0.1$ simulation takes much longer than $\mathcal{O}(300) \times f^{-2} t_s$ to reach core-collapse. The reason for this is related to the positive heat capacity of the core throughout much of its evolution. This point will be discussed in further detail below. Another result visible in \Cref{fig:core density} is that no rescaling can force the temporal evolution to be the same for different $f$ values. In particular, the time required to reach maximal core scales as $t_\text{max core} \propto f^{-1}$ (this is covered in \cref{app:max core scaling}).

\Cref{fig:collapse time} shows the collapse time $t_\collapse(f)$ as a function of $f$ for all simulation suites tested in this study. For $f\ge0.3$ a clear $\sigma_m$-independent universal trend is visible, which we find to be well described by,
\begin{equation}
t_\collapse \approx 306 f^{-2.1}t_s.
\label{eq:t_collapse}
\end{equation}
The $f=0.1$ run requires $2.5\times$ as long to reach core-collapse as would otherwise be expected from this fit, and hints at a different scaling behavior for small $f$. A similar N-body study of mixed SIDM–CDM halos in Ref.~\cite{Choquette_2019} found a steeper dependence of the collapse time on the SIDM fraction, $t_\mathrm{collapse}\propto f^{-3}$. This discrepancy may arise in part from differences in the numerical implementation, including the use of unequal-mass simulation particles. We leave a detailed investigation of its origin to future work.

\begin{figure*}[!t]
    \centering
    \includegraphics[width=0.48\textwidth]{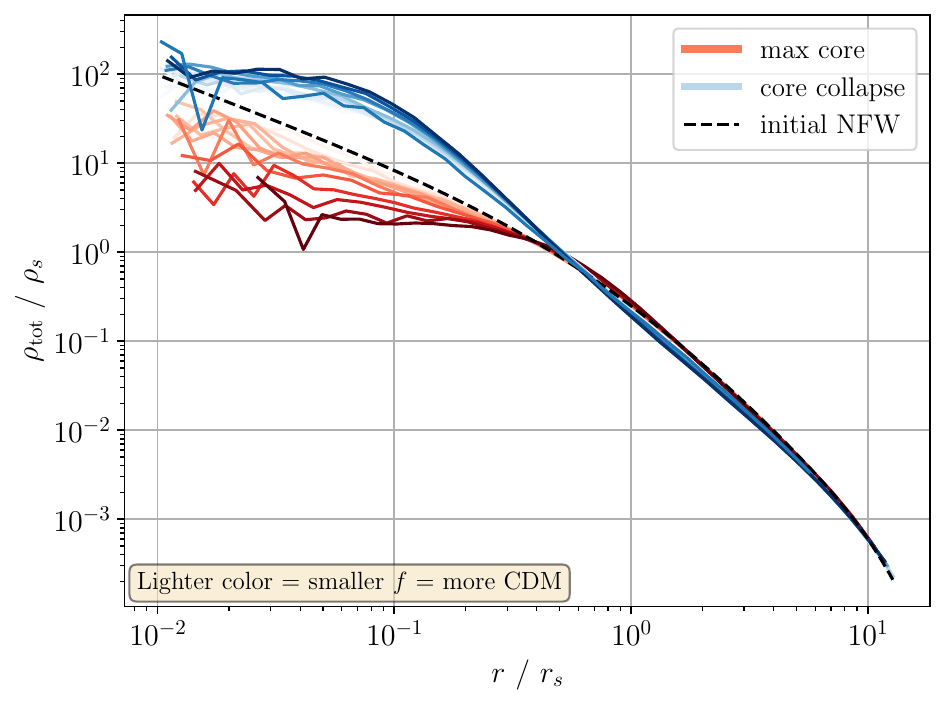}\hfill
    \includegraphics[width=0.48\textwidth]{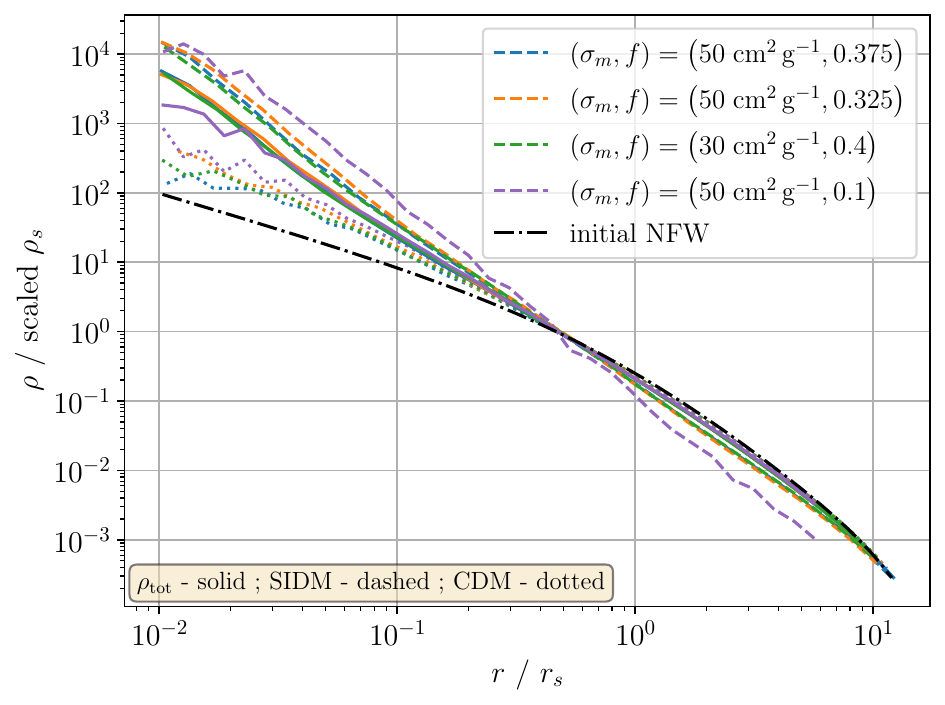}
     \caption{\textbf{Left:} Overall density profiles of the DM particles (SIDM+CDM) for the  $\sigma_m=\SI{50}{\sigmaunit}$ suite, for different values of $f$. Density is scaled by $\rho_s$ and radius is scaled by $r_s$. Red curves correspond to simulation snapshots at the time of maximal core for the SIDM component, and blue curves correspond to simulation snapshots at the time of core-collapse for the SIDM component (defined as the time when $\rho_\cSIDM = 100 f \rho_s$, and $\rho_\cSIDM = 300 f \rho_s$ for the $f=0.1$ run (see main text)). As above, for each set of curves, the shading corresponds to the value of $f$. The simulation with $f = 0.2$ that did not advance sufficiently in time, was not considered for the core-collapse curves. For all values of $f$ shown, the total DM density profiles at core-collapse are remarkably high in density and are also self similar. \textbf{Right:} Density of the DM particles for four select simulations that advanced significantly beyond $\rho_\cSIDM = 100 f \rho_s$, plotted deep within the core-collapse regime only. For each simulation, dashed curves correspond to the SIDM component (scaled to $f \rho_s$), dotted curves correspond to the CDM component (scaled to $(1-f) \rho_s$), and solid curves correspond to the combined SIDM+CDM density profiles (scaled to $\rho_s$). Radii are scaled to $r_s$. The initial NFW distribution is provided in black for reference.
     }
\label{fig:Total DM density}
\end{figure*}

Naively, one might have expected the collapse time to scale the same way $t_\text{max core}$ does, as $\propto f^{-1} t_s$, from reducing the SIDM density by $f$ at fixed velocity dispersion. However, the background CDM has the important effect of adding an external potential to the evolving SIDM halo, which can change the heat capacity of the SIDM component from negative (as expected for a self-gravitating system) to effectively positive. Therefore, gravothermal collapse for SIDM embedded in the background potential of (possibly evolving) CDM can completely change the temperature evolution of the SIDM. We show this explicitly below (see also a derivation from the fluid equations presented in \cref{app:fluid}).

The SIDM core 1D velocity dispersion $\nu_\cSIDM$ (which is directly related to its temperature) is plotted in \Cref{fig:core velocity dispersion SIDM} for the benchmark $\sigma_m=\SI{50}{\sigmaunit}$ simulation suite for values of $f$ ranging from $0.1$ to $1$. For the purely SIDM simulation ($f=1$), the dispersion increases rapidly at early times as heat flows into the cold core and then plateaus while heat begins to flow outwards, eventually leading to the final stage of runaway core-collapse. In that final stage, core temperature increase induces faster outwards heat flow, causing the core to collapse and heat up even more. As SIDM dominates less and less, the temperature increase at late times slows down since the SIDM becomes less and less self-gravitating. Eventually, the SIDM fraction becomes so small (below 0.3) that the SIDM heat capacity flips sign to positive. For these cases, as is shown by the dashed curve for $f=0.1$ in the figure, the core temperature actually decreases as the core density increases. The core density continues to grow slowly (see \Cref{fig:core density}), eventually reaching a high-enough value to turn the heat capacity in the core negative. At that point the temperature of the core increases again and a runaway core-collapse is achieved.

Another fundamental property of the SIDM self-similar solution is the scaling relations between the inner core parameters: $\rho_\cSIDM$, $r_\cSIDM$, and $\nu_\cSIDM$. The left panel of \Cref{fig:core scaling} presents the relation between the core density $\rho_\cSIDM$ and core 1D velocity dispersion $\nu_\cSIDM$ for different values of $f$ and the benchmark $\sigma_m=\SI{50}{\sigmaunit}$ suite. The core density is normalized to the values at maximal core so that all curves hit unity. The core velocity dispersion is normalized to $\nu_s$ in order to highlight that the dispersion at maximal core is almost $f$ independent (with its value set approximately by the total peak dispersion of the initial NFW profile).

The behavior described above is evident. During the coring phase, SIDM core density decreases while the core thermalizes and core temperature increases. During core-collapse, the core density increases \textit{for all $f$}, however the temperature only increases for $f$ approximately larger than $0.3$. The dashed curve shows the $f=0.1$ case with a prolonged period of core cooling while core density increases slowly, until eventually the core heats up and density increases rapidly in a runaway process. Also shown in this panel (dotted black) is the scaling implied by the Jeans equation, $\nu_c^2\propto G\rho_c r_c^2$, together with the measured relation $\rho_c\propto r_c^{-\alpha}$ for $f=1$ (see also Ref.~\cite{Outmezguine:2022bhq}).

The right panel of \Cref{fig:core scaling} shows the relation between $\rho_\cSIDM$ and $r_\cSIDM$, normalized to their maximum core values, for all cross sections and $f$ values simulated in this study.
Interestingly, the scaling between SIDM core density and SIDM core radius is almost independent of $f$ (and also of cross section, as is the case for $f=1$). The result is approximately the regular $\rho_\cSIDM \propto r_\cSIDM^{-2.3}$ found in e.g.~\cite{Balberg:2002,Outmezguine:2022bhq}.\footnote{Those studies find a value closer to $2.2$.} This is a direct consequence of the self-similar $\rho_\SIDM(r)$ profile shown in \Cref{fig:SIDM density}.

Having carefully analyzed the SIDM evolution observed in our simulations, we turn to the evolution of the overall DM halo which can potentially be directly connected to observables such as lensing or stellar velocity dispersions (the evolution of the CDM component is also presented in \cref{app:CDM evolution}). The left panel of \Cref{fig:Total DM density} shows $\rho_\mathrm{tot} = \rho_\SIDM + \rho_\CDM$ as a function of radius at the two times of interest: maximal core (red shades) and core-collapse as defined above (blue shades). Results are shown for the $\sigma_m=\SI{50}{\sigmaunit}$ suite and we have verified that results for other cross sections are similar. As before, dark colors correspond to large values of $f$ and light colors correspond to small values. Remarkably, we find that \textit{even when SIDM makes up only 30\% of the total DM halo, the entire halo undergoes a substantial increase in core density}, comparable to the result for an SIDM only halo with $f=1$. Furthermore, a significant increase in overall core density is also observed for fractions as low as 10\%, although the dynamical evolution manifests a different behavior than an SIDM only halo.

In the left panel of \cref{fig:Total DM density}, the core radii for all examples shown are around $r_c\approx 0.1 r_s$, due to the specific choice we have made to stop simulations when $\rho_\cSIDM \approx 100 f\rho_s$. The right panel shows a number of select simulations that were allowed to continue past this point, achieving a much denser inner core and a cuspy profile down to $r \approx \num{e-2} r_s$. Results are plotted only at the final snapshot of each simulation, SIDM shown as dashed curves and normalized to $f \rho_s$, CDM as dotted curves and normalized to $(1-f)\rho_s$, and total combined density as solid curves and normalized to $\rho_s$. The trend observed in the left panel persists, with the CDM density increasing as the SIDM collapses, causing a final total density profile that is very similar for the four examples plotted here. For the $f=0.1$ curve (which was produced by the extended \texttt{NSphere} run described above) we also observe a depletion of SIDM at $r>r_s$ by a factor of about 3 relative to the other runs.\footnote{At late times, energy conservation in the inner regions begins to degrade in the simulation, and this could also affect the density profile.} This could be due to different behavior for low $f$ systems, and / or to the much longer time this simulation was run. This can be potentially understood from solutions of fluid equations that describe such systems (see \cref{app:fluid}) which will be tested in a future study.

To gain intuition for the result in \cref{fig:Total DM density} it is instructive to understand how the CDM density profile evolves for different values of $f$. Those results are presented in \cref{app:CDM evolution} and \cref{app:fraction evolution}. We find that the CDM component evolves slightly in a way that tracks the SIDM component -- decreasing during core formation and then increasing during core-collapse. At late times, deep within the core-collapse phase, the SIDM density dominates the total density in the inner regions of the profile, and therefore the total density resembles that of the SIDM component. This turns out to be true even for subdominant SIDM fractions that have been studied here.

\section{Summary and Conclusions}

This study demonstrates that halos consisting of a mixture of self-interacting (in the long mean-free-path regime) and collisionless DM can undergo rapid increases in their central densities, even when SIDM is a subdominant fraction of the total DM density. This increased density occurs because the SIDM component can evolve towards core-collapse, eventually dominating the central density, and pushing the total density profile towards large values within the central region. The CDM component also increases in density during the SIDM core-collapse phase, although this increase is more mild than that of the SIDM. The scaled total density profile is just the weighted average of the two scaled components.

The evolution of the SIDM component for $f \gtrsim 0.3$ resembles that of $f=1$ in the sense that its heat capacity is negative, causing a runaway process as the core contracts, heats up, and increases its density. For smaller values of $f$, we find that CDM dominates the potential enough such that the heat capacity of the SIDM component becomes positive and the core-collapse behavior becomes qualitatively different. While densities can still increase significantly, the velocity dispersion of the core decreases for a prolonged period during this phase, and the core density increases much more slowly than in the regular case. Eventually, core densities become large enough that the SIDM core becomes self-gravitating and heat capacities become negative allowing runaway core-collapse to proceed.

For the initial conditions tested in this study, we find that the evolution of the SIDM component is self-similar in the sense that all time dependence enters only through the scales that appear in the solution. This is a known result for fully-SIDM halo evolution; we find that it remains true for the mixed model considered here, with the scales now involving an additional $f$-dependence. This $f$ dependence on scales is crucial for e.g. understanding how long a given setup will take to core-collapse. We find that the core-collapse for a mixed model with $f \gtrsim 0.3$ occurs within about $\mathcal{O}(300) f^{-2}t_s$. Therefore, decreasing the SIDM fraction creates an enormous increase in the time it takes to reach core-collapse. For smaller SIDM fractions, our extended $f=0.1$ simulation suggests an even stronger suppression of gravothermal collapse than predicted by extrapolating this scaling.

In the context of explaining lensing observables, isolated evolution of halos composed of mixed SIDM and CDM does indeed result in cuspy central regions dominated by SIDM and outer regions dominated by CDM. Such late time density profiles could be more immune to optically thick ram pressure stripping in their outskirts thus retaining an NFW-like profile in that region with a cuspy central region (we have not explicitly tested this in the current study). However, the time it takes to reach the collapsed regime is much longer than for the SIDM only case. For SIDM fractions $f \gtrsim 0.3$, the time to reach a centrally cuspy total density profile is approximately,
\begin{equation}
\frac{t_\collapse}{\SI{10}{\giga\yr}} \approx \pqty{\frac{0.8}{f}}^2 \pqty{\frac{\SI[per-mode=fraction]{50}{\sigmaunit}}{\sigma_{m,\mathrm{eff}}}} \pqty{\frac{\SI{e11}{\Msun}}{M_s}}^{1.5} \pqty{\frac{r_s}{\SI{9}{\kpc}}}^{3.5}
\end{equation}
and even longer (with a different $f$ scaling) for smaller $f$.

These results have broad implications for uSIDM models with $f \ll 1$. Such systems should be deep in the positive heat-capacity regime and evolve extremely slowly towards core-collapse and potentially black hole formation. Future work will investigate this regime by solving the fluid equations that describe the system.

Mixed SIDM-CDM models resemble halos with a collisionless stellar population evolving within the time-dependent potential of the SIDM component. Some of the intuition gained from this study should be applicable to these systems. In particular, we find that the collisionless component reacts to the SIDM component by decreasing in density when SIDM densities decrease and increasing in density when SIDM densities increase, and the collisionless component does not seem to have significant out-of-equilibrium behavior which could have resulted from the rapidly changing SIDM potential. One important caveat is that our study chose initial conditions for the collisionless component that have a rescaled density profile with respect to the SIDM component. This would not be the case for stars embedded within an SIDM halo. We will examine such systems in greater detail in future work.

Future work will also include solving the set of fluid equations that describe these systems. In \cref{fig:CDM velocity dispersion + entropy evolution} we have shown explicitly that entropy is conserved for the collisionless component, which supports neglecting its heat flux as an approximate closure for this set of equations.

This work sets the stage for studying the evolution of mixed SIDM and CDM halos. We find that evolution of such systems is extremely predictable and straightforward to understand. Our results have implications for direct observational probes such as lensing measurements, as well as indirect probes related to supermassive black hole seed formation. Our results are also directly applicable to understanding how stellar systems are expected to behave within an evolving SIDM halo.

\begin{acknowledgments}
This work was supported at JHU by NSF Grant No.\ 2412361 and NASA ATP Grant No.\ 80NSSC24K1226, and at UBC by an NSERC of Canada Discovery Grant. RB and OS are supported by the Israel Science Foundation (grant No. 3104/25), and by the NSF-BSF (grant No. 2024829).
\end{acknowledgments}

\appendix
\setcounter{figure}{0}
\renewcommand{\thefigure}{\thesection\arabic{figure}}\renewcommand{\theHfigure}{\thesection\arabic{figure}}
\crefalias{section}{appendix}
\crefalias{subsection}{appendix}

\section{Additional results}
This section provides some additional results that were not included in the main text: scaling relations between the maximal core density $\rho_\cmaxcore$ and maximal core time $t_\text{max core}$ with $f$, and the dynamical evolution of each of the two components (SIDM and CDM) as functions of time.
\subsection{Maximal core properties}
\label{app:max core scaling}

\begin{figure*}[!t]
    \centering
    \includegraphics[width=0.48\textwidth]{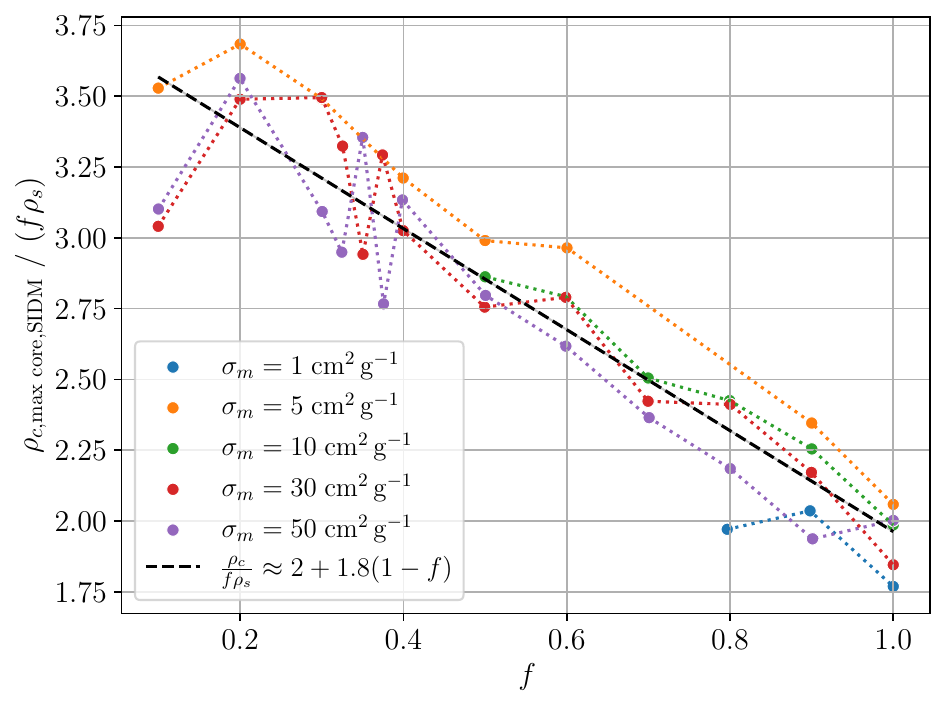}\hfill
    \includegraphics[width=0.48\textwidth]{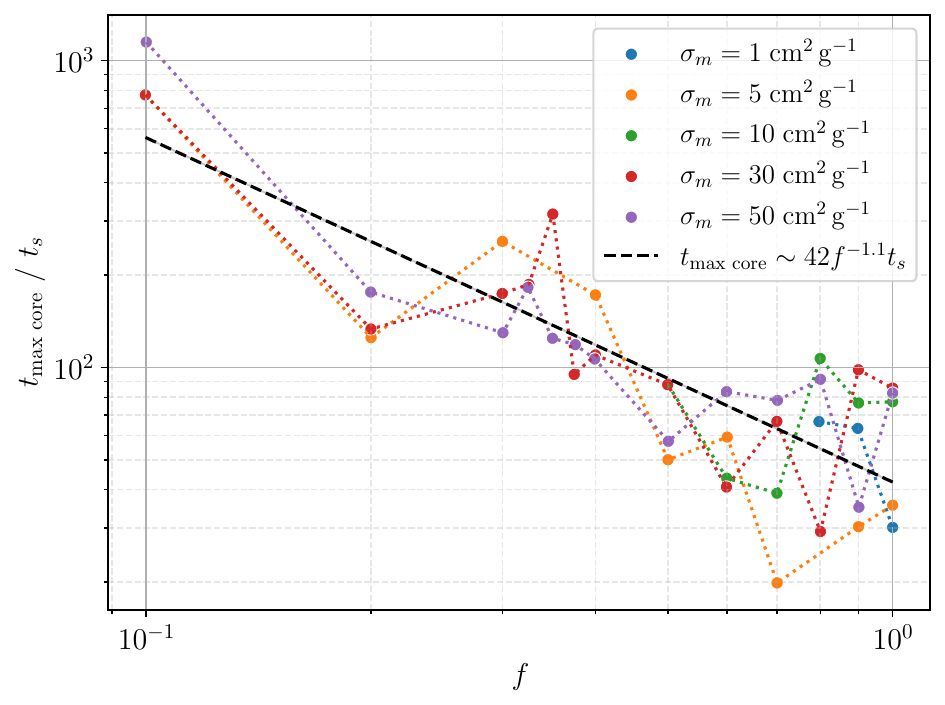}
     \caption{\textbf{Left:} Core density of the SIDM particles at the time of maximal core (the time when the core density is minimal) as a function of $f$ for all simulation suites in this study. Core densities are scaled by the initial scale density of the SIDM component $\rho_\sSIDM = f \rho_s$, and the colors correspond to different cross sections. There is a clear $\sigma_m$-independent trend of the form $\rho_\cmaxcore = (2+1.8(1-f)) f\rho_s$: the lower $f$, the deeper the relative CDM potential which prevents SIDM expansion. \textbf{Right:} The time it takes to reach max core for the SIDM particles as a function of $f$ for all simulation suites in this study. The time is scaled by $t_s$ (as was done in \Cref{fig:collapse time}). Here too there is no apparent $\sigma_m$-dependency (beyond that of $t_s$), and a fit over all data produces a scaling of $t_\text{max core} \propto f^{-1.1}$.}
\label{fig:max-core scaling}
\end{figure*}

\Cref{fig:max-core scaling} shows the universality of the $f$-dependence presented in the scales of \cref{fig:core density}. The left panel shows $\rho_\cmaxcore(f)$ as a function of $f$ for all simulation suites tested in this study. There is a clear trend that is independent of $\sigma_m$, which we find to be well described by,
\begin{equation}
\rho_\cmaxcore \approx (2 + 1.8(1-f)) f \rho_s.
\end{equation}
This relation is not a power-law, hinting at some qualitative change in coring behavior that we will study in future work by solving the fluid equations for this system.

The right panel of \Cref{fig:max-core scaling} similarly shows that the time required to reach maximal core has a simple $f$ dependence and is $\sigma_m$ independent. The results are somewhat noisy due to difficulty in pinpointing the minimum of an almost-flat function (the SIDM core density near max core). Despite this noise, when fitting over all suites we find a clear trend described by,
\begin{equation}
t_\text{max core} \approx 42 f^{-1.1} t_s.
\end{equation}
This matches prior results \cite{Pollack:2015}, and is \textit{different} from the scaling relation of $t_\collapse(f)$.

When thinking of the relative change in density for the SIDM fraction during the coring phase -- the SIDM core density decreases less (ends up with larger $\rho_\cmaxcore$) with respect to its initial $f\rho_s$ value, the smaller the value of $f$. The absolute time it takes to reach that stage increases as $f$ decreases.

\subsection{CDM evolution}
\label{app:CDM evolution}

\begin{figure}[t]
    \includegraphics[width=0.48\textwidth]{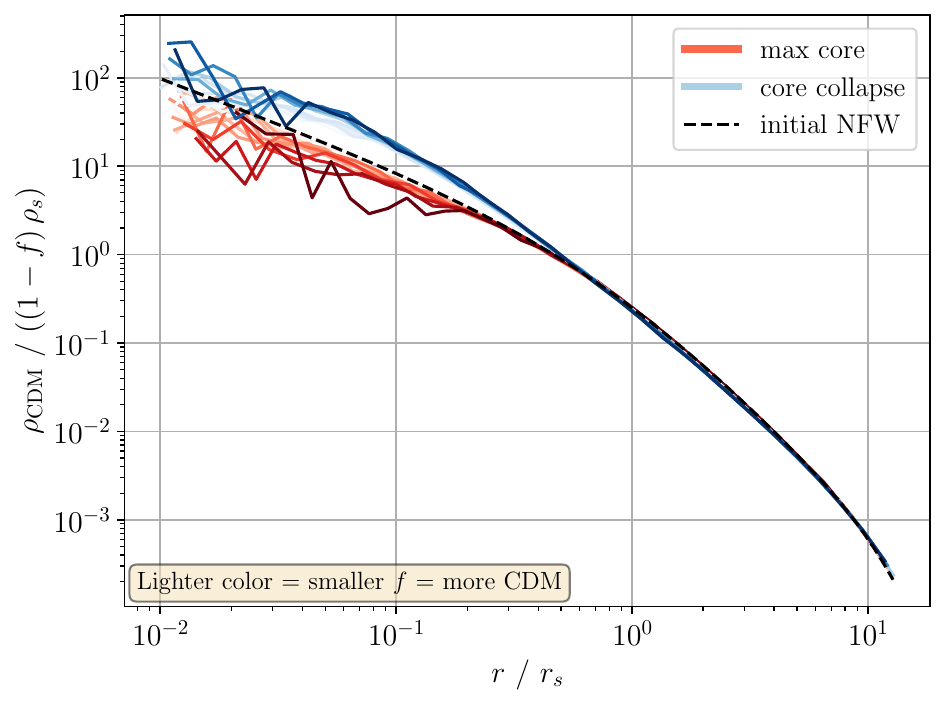}
     \caption{Density profiles of the CDM particles for the $\sigma_m = \SI{50}{\sigmaunit}$ suite, for different values of $f$. Density is scaled by $(1-f)\rho_s$ and radius is scaled by $r_s$. Red curves correspond to simulation snapshots at the time of maximal core for the SIDM component, and blue curves correspond to simulation snapshots at the time of core-collapse for the SIDM component (defined as the time when $\rho_\cSIDM = 100 f \rho_s$). As above, for each set of curves, the shading corresponds to the value of $f$. Simulations with $f < 0.3$ did not advance sufficiently in time, and were not considered for the core-collapse curves. For all values of $f$ the CDM drops in density during max-core and then increases in density as the SIDM compacts. For the $f \ge 0.3$ runs, the CDM density profiles at core-collapse also exhibit a consistent profile.}
\label{fig:CDM density}
\end{figure}

This study finds that the CDM component does not remain static and undergoes evolution that tracks the SIDM evolution, even when SIDM is subdominant. \Cref{fig:CDM density} shows the density profile of the CDM component at the times of maximal core (red colors) and core-collapse (blue colors) phases of the SIDM. This plot is the counterpart for \Cref{fig:Total DM density} which shows the same quantity for the total (SIDM+CDM) DM density. As shown in the figure, the CDM undergoes a drop in density during core formation but does not form a noticeable core. When the SIDM component reaches core-collapse its gravitational pull on the CDM particles causes an increase to the CDM density at low $r$.

\begin{figure*}[!t]
    \centering
    \includegraphics[width=0.48\textwidth]{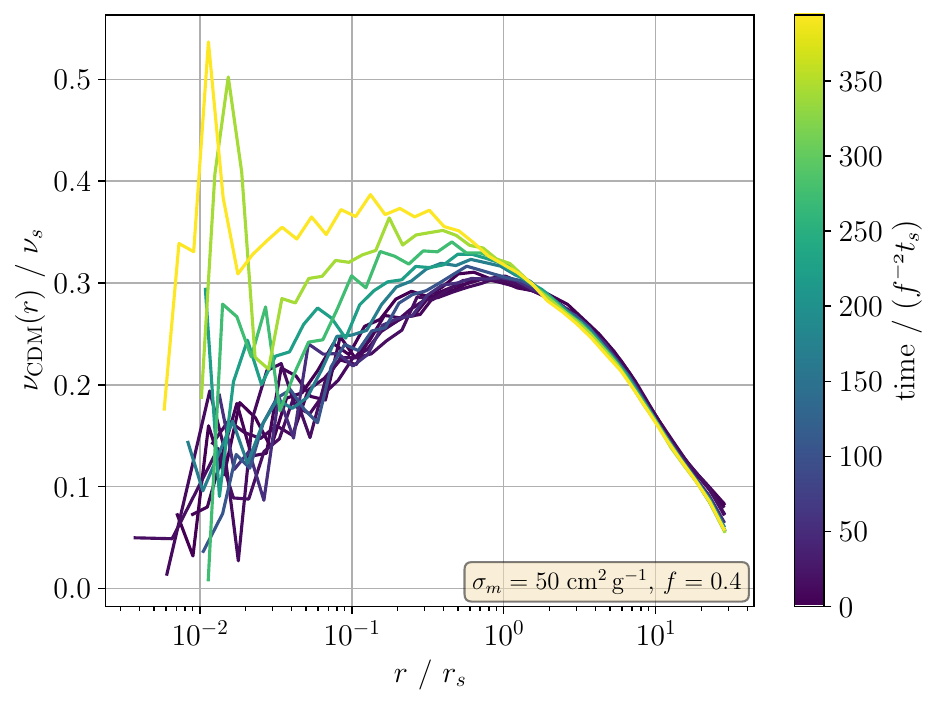}\hfill
    \includegraphics[width=0.48\textwidth]{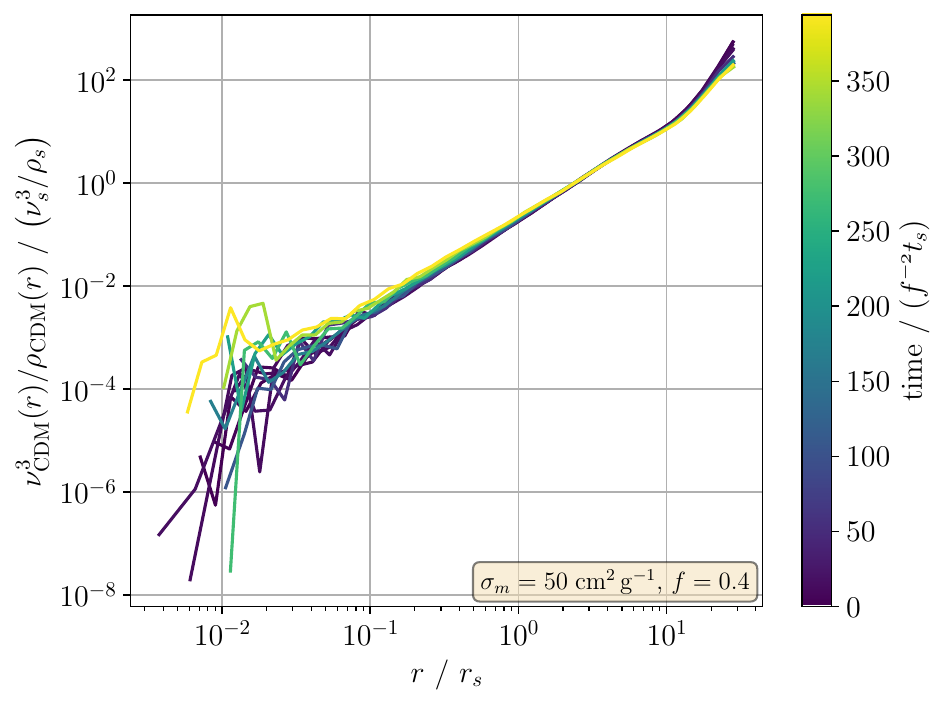}
     \caption{\textbf{Left:} Evolution of the 1D velocity dispersion of the CDM component only (scaled to $\nu_s$) as a function of radii (scaled to $r_s$) for different times, for the $\pqty{\sigma_m,f}=\pqty{\SI{50}{\sigmaunit},0.4}$ simulation. Different colored curves correspond to different times (scaled to $f^{-2}t_s$). At each recorded time-step, the CDM particles were aggregated into a grid in log-space and the standard deviation of the radial velocity was captured at each bin. For the vast duration of the simulation, the CDM maintains an almost time-constant velocity dispersion profile, and as the SIDM reaches core-collapse the velocity dispersion in the inner regions of the CDM begins to increase. \textbf{Right:} Evolution of $\nu_\CDM^3 / \rho_\CDM$ as a function of $r$ for different times. The y-axis is scaled by $\nu_s^3/\rho_s$, and radius is scaled to $r_s$. This quantity traces the CDM entropy $s_\CDM = \ln[(\nu_\CDM^3/\rho_\CDM)/(\nu_s^3/\rho_s)]$ throughout the halo evolution, showing that it remains constant in time at each $r$, with the noise at very-low $r$ attributed to the low particle count.}
\label{fig:CDM velocity dispersion + entropy evolution}
\end{figure*}

\Cref{fig:CDM velocity dispersion + entropy evolution} shows the explicit time evolution of the CDM component's 1D velocity dispersion (left panel) and the phase-space quantity $\nu_\CDM^3/\rho_\CDM$ (which traces the entropy $s_\CDM = \ln[(\nu_\CDM^3/\rho_\CDM)/(\nu_s^3/\rho_s)]$) (right panel) as functions of $r$, for a select simulation with $\sigma_m=\SI{50}{\sigmaunit}$ and $f=0.4$. We have verified that the other simulation suites provide similar results to those shown here. Different colored curves correspond to different snapshots in time. In the figure, velocity dispersion is scaled by $\nu_s$, $\nu_\CDM^3/\rho_\CDM$ is scaled by $\nu_s^3/\rho_s$, radii are scaled by $r_s$ and time is scaled by $f^{-2} t_s$ such that CDM evolution into the SIDM core-collapse stage is evident (see Eq.~\eqref{eq:t_collapse}).

As seen in the figure, for the vast duration of the run the CDM component maintains an almost constant velocity dispersion profile, and as the SIDM component reaches core-collapse (see \Cref{fig:core density}) the velocity dispersion in the inner regions of the CDM component begins to increase. The change in $\rho_\CDM(r)$ correlates with the change in $\nu_\CDM(r)$, such that the CDM entropy $s_\CDM$ remains constant, which matches the expectation for collisionless particles~\cite{Pollack:2015}.\footnote{With $\sigma_m\rightarrow0$, heat exchanged between CDM particles is negligible, and the external gravitational forces are slow and thus form a reversible process.} This result has implications for solving the fluid equations in such a mixed system, as will be described below.

\subsection{Spatial evolution of CDM and SIDM}
\label{app:fraction evolution}

\begin{figure*}[!t]
    \centering
    \includegraphics[width=0.48\textwidth]{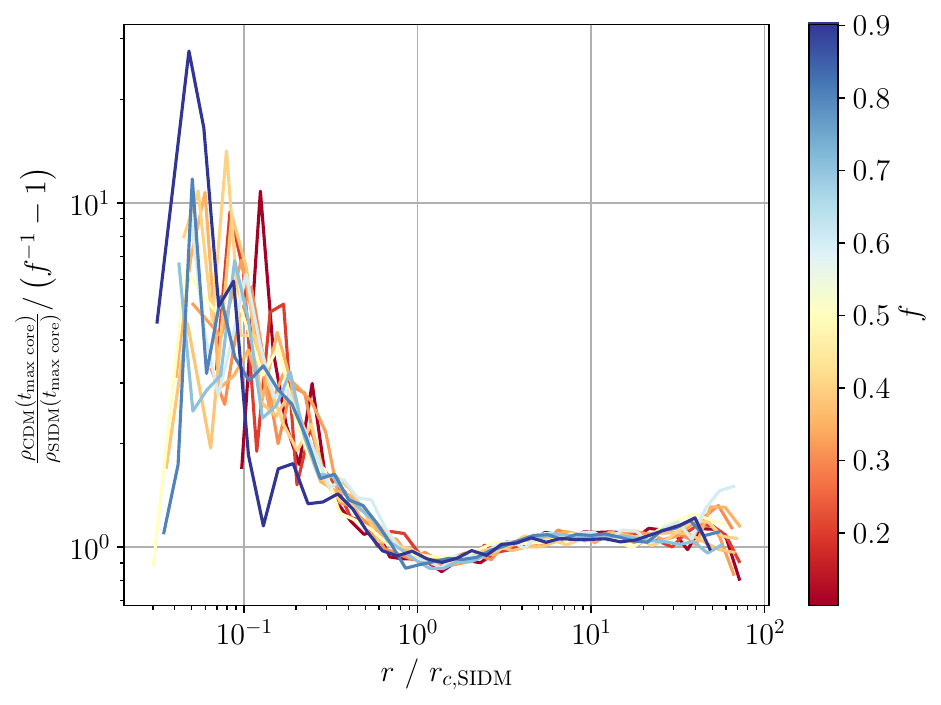}\hfill
    \includegraphics[width=0.48\textwidth]{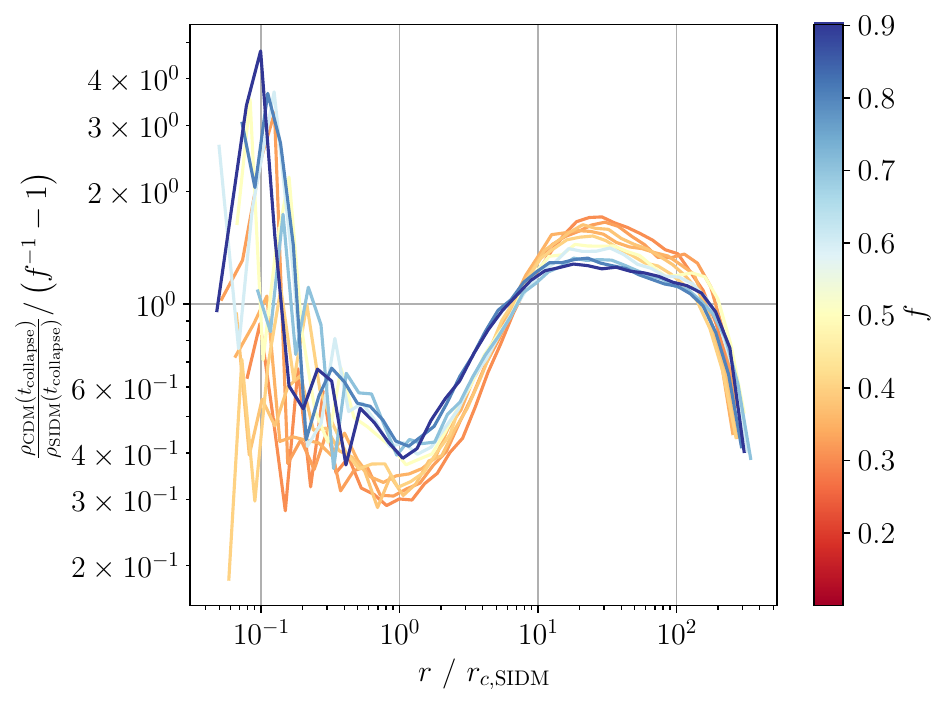}
     \caption{The density ratio of the CDM component to the SIDM component normalized to their initial ratio $f^{-1}-1$, as functions of $r$ normalized to the SIDM core radius $r_\cSIDM$. Values above unity correspond to CDM exceeding its initial fraction with respect to SIDM and vice versa. Both panels show results for the $\sigma_m=50$ cm$^2$/g suite and different colors correspond to different values of $f$. \textbf{Left:} The density ratios at the time of maximal core. During this time the ratio is almost $f$-independent. As the SIDM migrates out of the inner-core, it leaves it dominated by CDM, and overpopulates the region around the core radius. \textbf{Right:} The density ratios during core-collapse (only runs with $f\ge0.3$ are shown). As the SIDM collapses into the center, it becomes dominant over the CDM within the inner core, and leaves the outskirts slightly depleted of SIDM. At this time, the higher $f$ is, i.e. the more dominant the SIDM is in general, the less significant this effect is, due to CDM reacting to the SIDM evolution, thus lowering the impact on the density ratio.}
\label{fig:density ratio}
\end{figure*}

\Cref{fig:density ratio} presents the ratio between the CDM and SIDM components $\rho_\CDM / \rho_\SIDM$, as a function of $r$ at the time of maximal core (left panel) and at core-collapse (right panel) for the $\sigma_m=50$ cm$^2$/g suite. Different colored curves correspond to different values of $f$. In both panels, the ratio is normalized to its value at $t=0$, ($f^{-1}-1$), such that curves above $1$ correspond to an increase in CDM over SIDM with respect to their initial ratio, and vice-versa.

During core formation SIDM migrates out of the core allowing CDM to dominate more than its initial fraction. Then, during core-collapse, SIDM flows into the core and dominates over CDM beyond its initial fraction. The higher the value of $f$, i.e. the more dominant SIDM is initially, the smaller the magnitude of this effect is during core-collapse -- blue curves are slightly above red curves in the right panel of the figure. This is due to CDM reacting to the SIDM evolution, thus lowering the impact on the ratio between the two.

\section{Fluid description}
\label{app:fluid}

A useful alternative to simulating mixed SIDM--CDM systems is to evolve them using a fluid description. It is not immediately obvious that such a fluid description indeed exists. SIDM in both the long and short mean-free-path regimes is well described by an equation of state, the first three moments of the Boltzmann equation, and a closure of these moments in the form of a Fourier heat flux equation~\cite{Balberg:2002}. In a system comprising multiple species of particles that only interact gravitationally, the equations are modified. The moments of the Boltzmann equations can be written as,
\begin{eqnarray}
\pdv{\rho_i}{t} & = & -\frac{1}{r^2} \pdv{\pqty{r^2 \rho_i u_i}}{r} \label{eq:Continuity equation} \\
\pdv{\pqty{\rho_i \nu_i^2}}{r} & = & -\frac{G M_\mathrm{tot} \rho_i}{r^2} \label{eq:Jeans equation} \\
\pdv{L_i}{r} & = & -4 \pi r^2 \rho_i \nu_i^2 \pqty{\pdv{t}+u_i\pdv{r}} \ln \pqty{\frac{\nu_i^3}{\rho_i}} \label{eq:Energy equation}
\end{eqnarray}
where the $i$ index refers to the species -- SIDM or CDM, $u_i$ is the bulk velocity of the species, and $L_i$ is its luminosity. The enclosed mass $M_\mathrm{tot}$ is given by integrating the sum of DM components,
\begin{equation}
\label{eq:continuity equation sum}
\pdv{M_\mathrm{tot}}{r} = 4\pi r^2 \sum_i \rho_i.
\end{equation}
The closure requirement chosen in Ref.~\cite{Pollack:2015} is,
\begin{equation}
\frac{L_i}{4 \pi r^2} = \begin{cases} 
  -\kappa \pdv{\nu_i^2}{r} & i = \text{SIDM} \\
  0 & i = \text{CDM}.
\end{cases}
\end{equation}
where $\kappa$ is a heat flux coefficient. \Cref{fig:CDM velocity dispersion + entropy evolution} potentially supports this closure,\footnote{We have shown that the time derivative term in \cref{eq:Energy equation} is small.} but it should be further validated when using the full set of equations. Specifically, the assumption of zero luminosity for CDM should be validated, and we leave this for future work to be done before attempting to solve this set of equations. In what follows we simply use the equations, and in particular the Jeans \cref{eq:Jeans equation}, to gain intuition regarding the heat capacity of the system.

The Jeans equation for the SIDM component can be rearranged in the form,
\begin{equation}
\pdv{\ln\rho_\SIDM}{\ln r} \nu_\SIDM^2 + r \pdv{\nu_\SIDM^2}{r} = -\frac{G M_\mathrm{tot}}{r}.
\end{equation}
Numerically, we find that the second term is small near the core. Assuming the log-slope of the density to be approximately constant, $\partial\ln \rho_i/\partial\ln r = -\alpha_i$, the Jeans equation when evaluated just beyond the core becomes,
\begin{equation}
\nu^2_\cSIDM \approx \frac{G M_\mathrm{tot}(r_c)}{r_c \alpha_\SIDM}.
\label{eq:nu_c_scale}
\end{equation}
Namely, the SIDM core's temperature is controlled by the ratio of the core's \textit{total} enclosed mass and its radius.

Consider two extreme cases:
\begin{enumerate}
\item The total density is dominated by the SIDM component and is approximately constant below the core radius, with $\rho_\mathrm{tot} = \rho_c \propto \rho_s\pqty{r_c/r_s}^{-\alpha_\SIDM}$. Then, the core mass is simply,
\begin{equation}
M(r_c) \approx \frac{4}{3} \pi r_c^3 \rho_c \propto \frac{M_s}{3} \pqty{\frac{r_c}{r_s}}^{3-\alpha_\SIDM},
\end{equation}
and \cref{eq:nu_c_scale} gives
\begin{equation}
\label{eq:core_temp_sidm}
\pqty{\frac{\nu_\cSIDM}{\nu_s}}^2 \propto \pqty{\frac{r_c}{r_s}}^{2-\alpha_\SIDM}.
\end{equation}
Since during core-collapse heat flows outwards while the core contracts, i.e. $r_c$ shrinks, the temperature increases as long as $\alpha_\SIDM > 2$, and the heat capacity is negative. This is reminiscent of the usual SIDM-only case.
\item The total density is dominated by the CDM component and is approximately an NFW profile with $\rho_\mathrm{tot} \propto r^{-\alpha_\mathrm{NFW}}$ with $\alpha_\mathrm{NFW} = 1$ below the SIDM core radius. Then, the total enclosed mass within the core radius is
\begin{equation}
M_\mathrm{tot}(r_c) \propto \frac{M_s}{3-\alpha_\mathrm{NFW}} \pqty{\frac{r_c}{r_s}}^{3-\alpha_\mathrm{NFW}},
\end{equation}
with the same functional form as before. In this case \cref{eq:nu_c_scale} gives
\begin{equation}
\label{eq:core_temp_cdm}
\pqty{\frac{\nu_\cSIDM}{\nu_s}}^2 \propto \pqty{\frac{r_c}{r_s}}^{2-\alpha_\mathrm{NFW}} = \frac{r_c}{r_s}.
\end{equation}
Here, the relation is inverted. As heat flows outwards and $r_c$ shrinks, the core temperature drops (i.e. $\nu_c$ drops). This is the behavior expected of a system with a positive heat capacity.
\end{enumerate}
This transition from negative to positive heat capacity is observed in our simulation suites.

\section{Evaluation of core properties}
\label{app:inner core definition}

This section describes the numerical prescription used in this study to evaluate the SIDM core's radius, density and velocity dispersion. In an $N$-body simulation, only regions of phase space with sufficient particle counts can be sampled. It is therefore challenging to identify the core properties when its size becomes extremely small, since low particle counts at low $r$ can lead to noisy estimators.

In each snapshot, each particle within the simulation has a radial location and a radial velocity, $\{(r_i,v_i)\}$. For a given species, we begin by aggregating the particles into a discrete grid, by splitting the range $\bqty{\min r_i,\max r_i}$ into 150 evenly spaced log-space bins. In each bin $j$ with bin edges $\bqty{R_{j-\frac{1}{2}},R_{j+\frac{1}{2}}}$ the density $\rho_j$ is estimated by the sum of all masses with $r_i \in \bqty{R_{j-\frac{1}{2}},R_{j+\frac{1}{2}}}$ divided by the bin volume $\frac{4}{3}\pi \pqty{R_{j+\frac{1}{2}}^3-R_{j-\frac{1}{2}}^3}$ (for our case with equal-mass particles, the sum of masses is given simply by $N(\text{particles in bin}) / N(\text{particles total}) \times M_\mathrm{tot}$).

We then evaluate the inner core density by considering a sliding window of 5 bins, and calculating the mean density within the window $\expval{\rho_j}_5$, with standard deviation $\sigma_{j5}$. To avoid noisy grid cells, and only consider regions that do not have an internal trend (i.e. beyond the inner-core), we only consider mean density values for which $\sigma_{j5}/\expval{\rho_j}_5 < 0.1$. We then average all accepted values of $\expval{\rho_j}_5$ to form an initial estimator for the core density, $\hat{\rho}_c$. Finally, we search all grid bins for the bin for which the density $\rho_j$ is the closest to $0.5\hat{\rho}_c$, and declare the center of this bin as the core radius $r_c$. To avoid edge conditions, we skip the first half-window-worth of grid cells (i.e. the first 2).

Finally, we consider only particles below $r_c$ (discarding the discrete bins), and define the core's density $\rho_c$ by the summed mass of the 10\% of particles with the smallest $r$, divided by the volume of the 10\%-quantile of the radius sample. The core's 1D velocity dispersion $\nu_c$ is estimated as the standard deviation over all particles with $r_i < r_c$.

\bibliography{refs}

@misc{Natarajan:2026ztd,
    author = "Natarajan, Priyamvada and Chiang, Barry T. and Dutra, Isaque",
    title = "{New CDM Crisis Revealed by Multi-Scale Cluster Lensing}",
    eprint = "2601.07909",
    archivePrefix = "arXiv",
    primaryClass = "astro-ph.CO",
    month = "1",
    year = "2026"
}

@article{Spergel:1999mh,
    author = "Spergel, David N. and Steinhardt, Paul J.",
    title = "{Observational evidence for selfinteracting cold dark matter}",
    eprint = "astro-ph/9909386",
    archivePrefix = "arXiv",
    doi = "10.1103/PhysRevLett.84.3760",
    journal = "Phys. Rev. Lett.",
    volume = "84",
    pages = "3760--3763",
    year = "2000"
}

@article{Tulin:2017ara,
    author = "Tulin, Sean and Yu, Hai-Bo",
    title = "{Dark Matter Self-interactions and Small Scale Structure}",
    eprint = "1705.02358",
    archivePrefix = "arXiv",
    primaryClass = "hep-ph",
    doi = "10.1016/j.physrep.2017.11.004",
    journal = "Phys. Rept.",
    volume = "730",
    pages = "1--57",
    year = "2018"
}

@article{Navarro:1996gj,
    author = "Navarro, Julio F. and Frenk, Carlos S. and White, Simon D. M.",
    title = "{A Universal density profile from hierarchical clustering}",
    eprint = "astro-ph/9611107",
    archivePrefix = "arXiv",
    doi = "10.1086/304888",
    journal = "Astrophys. J.",
    volume = "490",
    pages = "493--508",
    year = "1997"
}

@article{Palubski:2024ibb,
    author = "Palubski, Igor and Slone, Oren and Kaplinghat, Manoj and Lisanti, Mariangela and Jiang, Fangzhou",
    title = "{Numerical challenges in modeling gravothermal collapse in Self-Interacting Dark Matter halos}",
    eprint = "2402.12452",
    archivePrefix = "arXiv",
    primaryClass = "astro-ph.CO",
    doi = "10.1088/1475-7516/2024/09/074",
    journal = "JCAP",
    volume = "09",
    pages = "074",
    year = "2024"
}

@article{Buckley:2017ijx,
    author = "Buckley, Matthew R. and Peter, Annika H. G.",
    title = "{Gravitational probes of dark matter physics}",
    eprint = "1712.06615",
    archivePrefix = "arXiv",
    primaryClass = "astro-ph.CO",
    doi = "10.1016/j.physrep.2018.07.003",
    journal = "Phys. Rept.",
    volume = "761",
    pages = "1--60",
    year = "2018"
}

@article{Kaplinghat:2015aga,
    author = "Kaplinghat, Manoj and Tulin, Sean and Yu, Hai-Bo",
    title = "{Dark Matter Halos as Particle Colliders: Unified Solution to Small-Scale Structure Puzzles from Dwarfs to Clusters}",
    eprint = "1508.03339",
    archivePrefix = "arXiv",
    primaryClass = "astro-ph.CO",
    doi = "10.1103/PhysRevLett.116.041302",
    journal = "Phys. Rev. Lett.",
    volume = "116",
    number = "4",
    pages = "041302",
    year = "2016"
}

@article{Kamada:2016euw,
    author = "Kamada, Ayuki and Kaplinghat, Manoj and Pace, Andrew B. and Yu, Hai-Bo",
    title = "{How the Self-Interacting Dark Matter Model Explains the Diverse Galactic Rotation Curves}",
    eprint = "1611.02716",
    archivePrefix = "arXiv",
    primaryClass = "astro-ph.GA",
    doi = "10.1103/PhysRevLett.119.111102",
    journal = "Phys. Rev. Lett.",
    volume = "119",
    number = "11",
    pages = "111102",
    year = "2017"
}

@article{Correa:2020qam,
    author = "Correa, Camila A.",
    title = "{Constraining velocity-dependent self-interacting dark matter with the Milky Way\textquoteright{}s dwarf spheroidal galaxies}",
    eprint = "2007.02958",
    archivePrefix = "arXiv",
    primaryClass = "astro-ph.GA",
    doi = "10.1093/mnras/stab506",
    journal = "Mon. Not. Roy. Astron. Soc.",
    volume = "503",
    number = "1",
    pages = "920--937",
    year = "2021"
}

@article{Zeng:2021ldo,
    author = "Zeng, Zhichao Carton and Peter, Annika H. G. and Du, Xiaolong and Benson, Andrew and Kim, Stacy and Jiang, Fangzhou and Cyr-Racine, Francis-Yan and Vogelsberger, Mark",
    title = "{Core-collapse, evaporation, and tidal effects: the life story of a self-interacting dark matter subhalo}",
    eprint = "2110.00259",
    archivePrefix = "arXiv",
    primaryClass = "astro-ph.CO",
    doi = "10.1093/mnras/stac1094",
    journal = "Mon. Not. Roy. Astron. Soc.",
    volume = "513",
    number = "4",
    pages = "4845--4868",
    year = "2022"
}

@article{Correa:2022dey,
    author = "Correa, Camila A. and Schaller, Matthieu and Ploeckinger, Sylvia and Anau Montel, Noemi and Weniger, Christoph and Ando, Shin\textquoteright{}ichiro",
    title = "{TangoSIDM: tantalizing models of self-interacting dark matter}",
    eprint = "2206.11298",
    archivePrefix = "arXiv",
    primaryClass = "astro-ph.GA",
    doi = "10.1093/mnras/stac2830",
    journal = "Mon. Not. Roy. Astron. Soc.",
    volume = "517",
    number = "2",
    pages = "3045--3063",
    year = "2022"
}

@article{Nadler:2023nrd,
    author = "Nadler, Ethan O. and Yang, Daneng and Yu, Hai-Bo",
    title = "{A Self-interacting Dark Matter Solution to the Extreme Diversity of Low-mass Halo Properties}",
    eprint = "2306.01830",
    archivePrefix = "arXiv",
    primaryClass = "astro-ph.GA",
    doi = "10.3847/2041-8213/ad0e09",
    journal = "Astrophys. J. Lett.",
    volume = "958",
    number = "2",
    pages = "L39",
    year = "2023"
}

@article{Yang:2022mxl,
    author = "Yang, Daneng and Nadler, Ethan O. and Yu, Hai-Bo",
    title = "{Strong Dark Matter Self-interactions Diversify Halo Populations within and surrounding the Milky Way}",
    eprint = "2211.13768",
    archivePrefix = "arXiv",
    primaryClass = "astro-ph.GA",
    doi = "10.3847/1538-4357/acc73e",
    journal = "Astrophys. J.",
    volume = "949",
    number = "2",
    pages = "67",
    year = "2023"
}

@article{Colin:2002nk,
    author = "Colin, Pedro and Avila-Reese, Vladimir and Valenzuela, Octavio and Firmani, Claudio",
    title = "{Structure and subhalo population of halos in a selfinteracting dark matter cosmology}",
    eprint = "astro-ph/0205322",
    archivePrefix = "arXiv",
    doi = "10.1086/344259",
    journal = "Astrophys. J.",
    volume = "581",
    pages = "777--793",
    year = "2002"
}

@article{Kochanek:2000pi,
    author = "Kochanek, C. S. and White, Martin J.",
    title = "{A Quantitative study of interacting dark matter in halos}",
    eprint = "astro-ph/0003483",
    archivePrefix = "arXiv",
    doi = "10.1086/317149",
    journal = "Astrophys. J.",
    volume = "543",
    pages = "514",
    year = "2000"
}

@article{Outmezguine:2022bhq,
    author = "Outmezguine, Nadav Joseph and Boddy, Kimberly K. and Gad-Nasr, Sophia and Kaplinghat, Manoj and Sagunski, Laura",
    title = "{Universal gravothermal evolution of isolated self-interacting dark matter halos for velocity-dependent cross-sections}",
    eprint = "2204.06568",
    archivePrefix = "arXiv",
    primaryClass = "astro-ph.GA",
    doi = "10.1093/mnras/stad1705",
    journal = "Mon. Not. Roy. Astron. Soc.",
    volume = "523",
    number = "3",
    pages = "4786--4800",
    year = "2023"
}

@article{Zentner:2022xux,
    author = "Zentner, Aidan and Dandavate, Siddharth and Slone, Oren and Lisanti, Mariangela",
    title = "{A critical assessment of solutions to the galaxy diversity problem}",
    eprint = "2202.00012",
    archivePrefix = "arXiv",
    primaryClass = "astro-ph.GA",
    doi = "10.1088/1475-7516/2022/07/031",
    journal = "JCAP",
    volume = "2022",
    number = "07",
    pages = "031",
    year = "2022"
}

@article{Slone:2021nqd,
    author = "Slone, Oren and Jiang, Fangzhou and Lisanti, Mariangela and Kaplinghat, Manoj",
    title = "{Orbital evolution of satellite galaxies in self-interacting dark matter models}",
    eprint = "2108.03243",
    archivePrefix = "arXiv",
    primaryClass = "astro-ph.CO",
    doi = "10.1103/PhysRevD.107.043014",
    journal = "Phys. Rev. D",
    volume = "107",
    number = "4",
    pages = "043014",
    year = "2023"
}

@misc{Kamionkowski:2025uae,
    author = "Kamionkowski, Marc and Sigurdson, Kris R.",
    title = "{Evolution of self-gravitating spherical dark-matter halos with and without new physics}",
    eprint = "2504.13996",
    archivePrefix = "arXiv",
    primaryClass = "astro-ph.GA",
    month = "4",
    year = "2025",
}

@misc{Gurian:2025zpc,
    author = "Gurian, James and May, Simon",
    title = "{Core Collapse Beyond the Fluid Approximation: The Late Evolution of Self-Interacting Dark Matter Halos}",
    eprint = "2505.15903",
    archivePrefix = "arXiv",
    primaryClass = "astro-ph.CO",
    month = "5",
    year = "2025",
}

@misc{Kamionkowski:2025fat,
    author = "Kamionkowski, Marc and Sigurdson, Kris and Slone, Oren",
    title = "{Numerical evolution of self-gravitating halos of self-interacting dark matter}",
    eprint = "2506.04334",
    archivePrefix = "arXiv",
    primaryClass = "astro-ph.CO",
    month = "6",
    year = "2025",
}

@article{Pollack:2015,
   title={SUPERMASSIVE BLACK HOLES FROM ULTRA-STRONGLY SELF-INTERACTING DARK MATTER},
   volume={804},
   ISSN={1538-4357},
   url={http://dx.doi.org/10.1088/0004-637X/804/2/131},
   DOI={10.1088/0004-637x/804/2/131},
   number={2},
   journal={The Astrophysical Journal},
   publisher={American Astronomical Society},
   author={Pollack, Jason and Spergel, David N. and Steinhardt, Paul J.},
   year={2015},
   month=May,
   pages={131},
}

@article{Balberg:2002,
   title={Self‐Interacting Dark Matter Halos and the Gravothermal Catastrophe},
   volume={568},
   ISSN={1538-4357},
   url={http://dx.doi.org/10.1086/339038},
   DOI={10.1086/339038},
   number={2},
   journal={The Astrophysical Journal},
   publisher={American Astronomical Society},
   author={Balberg, Shmuel and Shapiro, Stuart L. and Inagaki, Shogo},
   year={2002},
   month=Apr, pages={475–487} }

@misc{bosch2026fastrevisedcalibrationsidm,
    title={Not so Fast: Revised Calibration of {SIDM} Core Collapse},
    author={Frank C. van den Bosch and Yarone M. Tokayer},
    year={2026},
    eprint={2610.28890},
    archivePrefix={arXiv},
    primaryClass={astro-ph.CO},
    url={https://arxiv.org/abs/2610.28890},
}

@article{Vogelsberger_2014,
   title={Dwarf galaxies in {CDM} and {SIDM} with baryons: observational probes of the nature of dark matter},
   volume={444},
   ISSN={0035-8711},
   url={http://dx.doi.org/10.1093/mnras/stu1713},
   DOI={10.1093/mnras/stu1713},
   number={4},
   journal={Monthly Notices of the Royal Astronomical Society},
   publisher={Oxford University Press (OUP)},
   author={Vogelsberger, Mark and Zavala, Jesus and Simpson, Christine and Jenkins, Adrian},
   year={2014},
   month=sep, pages={3684--3698} }

@article{Roberts_2025,
   title={Gravothermal collapse and the diversity of galactic rotation curves},
   volume={111},
   ISSN={2470-0029},
   url={http://dx.doi.org/10.1103/PhysRevD.111.103041},
   DOI={10.1103/physrevd.111.103041},
   number={10},
   journal={Physical Review D},
   publisher={American Physical Society (APS)},
   author={Roberts, M. Grant and Kaplinghat, Manoj and Valli, Mauro and Yu, Hai-Bo},
   pages={103041},
   year={2025},
   month=may }

@article{Adhikari_2025,
   title={Astrophysical tests of dark matter self-interactions},
   volume={97},
   ISSN={1539-0756},
   url={http://dx.doi.org/10.1103/m2vm-59y3},
   DOI={10.1103/m2vm-59y3},
   number={4},
   journal={Reviews of Modern Physics},
   publisher={American Physical Society (APS)},
   author={Adhikari, Susmita and Banerjee, Arka and Boddy, Kimberly K. and Cyr-Racine, Francis-Yan and Desmond, Harry and Dvorkin, Cora and Jain, Bhuvnesh and Kahlhoefer, Felix and Kaplinghat, Manoj and Nierenberg, Anna and Peter, Annika H. G. and Robertson, Andrew and Sakstein, Jeremy and Zavala, Jesús},
   pages={045004},
   year={2025},
   month=dec }

@article{Chiang_2026,
   title={Constraining the Nature of Dark Matter from Tidal Radii of Cluster Galaxy Subhalos},
   volume={997},
   ISSN={1538-4357},
   url={http://dx.doi.org/10.3847/1538-4357/ae23c1},
   DOI={10.3847/1538-4357/ae23c1},
   number={1},
   journal={The Astrophysical Journal},
   publisher={American Astronomical Society},
   author={Chiang, Barry T. and Dutra, Isaque and Natarajan, Priyamvada},
   year={2026},
   month=jan, pages={106}, eprint={2511.14726}, archivePrefix={arXiv}, primaryClass={astro-ph.CO} }

@misc{kamionkowski2025gravothermalcollapseselfinteractingdarkmatter,
      title={Gravothermal collapse of self-interacting dark-matter halos with anisotropic velocity distributions}, 
      author={Marc Kamionkowski and Kris Sigurdson},
      year={2025},
      eprint={2510.23705},
      archivePrefix={arXiv},
      primaryClass={astro-ph.CO},
      url={https://arxiv.org/abs/2510.23705}, 
}

@article{Plank2018,
    author = "Aghanim, N. and others",
    collaboration = "Planck",
    title = "{Planck 2018 results. VI. Cosmological parameters}",
    eprint = "1807.06209",
    archivePrefix = "arXiv",
    primaryClass = "astro-ph.CO",
    doi = "10.1051/0004-6361/201833910",
    journal = "Astron. Astrophys.",
    volume = "641",
    pages = "A6",
    year = "2020"
}

@article{Choquette_2019,
   title={Early formation of supermassive black holes via dark matter self-interactions},
   volume={2019},
   ISSN={1475-7516},
   url={http://dx.doi.org/10.1088/1475-7516/2019/07/036},
   DOI={10.1088/1475-7516/2019/07/036},
   number={07},
   journal={Journal of Cosmology and Astroparticle Physics},
   publisher={IOP Publishing},
   author={Choquette, Jeremie and Cline, James M. and Cornell, Jonathan M.},
   year={2019},
   month=July, pages={036–036} }

@misc{arani2026darkmatterpolytonalitysignatures,
      title={Dark Matter Polytonality: Signatures of Fractional Self-Interacting Dark Matter on Halo Structure}, 
      author={Shahed Shayan Arani and Sandip Roy and Ethan O. Nadler},
      year={2026},
      eprint={2612.17819},
      archivePrefix={arXiv},
      primaryClass={astro-ph.CO},
      url={https://arxiv.org/abs/2612.17819}, 
}

\end{document}